\documentclass[11pt,reqno]{amsart}
\usepackage[T1]{fontenc}
\usepackage{lmodern,amssymb}
\usepackage{enumitem}
\usepackage{tikz}
\usetikzlibrary{arrows.meta,decorations.markings}
\usepackage[hidelinks]{hyperref}
\newtheorem{theorem}{Theorem}[section]
\newtheorem{proposition}[theorem]{Proposition}
\newtheorem{lemma}[theorem]{Lemma}
\theoremstyle{remark}
\newtheorem{remark}[theorem]{Remark}
\numberwithin{equation}{section}

\newcommand{\R}{\mathbb R}
\newcommand{\A}{\mathbf A}
\newcommand{\jj}{\mathbf j}
\newcommand{\jp}{\mathbf j^{\rm p}}
\newcommand{\et}{\mathbf e_\theta}
\newcommand{\dd}{\,\mathrm d}
\newcommand{\cA}{\mathcal A}
\newcommand{\dion}{\delta_{\mathrm{ion}}}
\newcommand{\Wt}{\widetilde W}
\newcommand{\gt}{\tilde g}
\DeclareMathOperator{\sech}{sech}

\DeclareMathOperator{\Div}{div}
\DeclareMathOperator{\re}{Re}
\DeclareMathOperator{\im}{Im}

\title[Nonuniqueness for density and total current]{A counterexample to the
total-current Hohenberg--Kohn conjecture with bounded potentials and full
Coulomb coupling}
\author{A.~Laestadius}
\address{Department of Mathematical Sciences, Chalmers University of
Technology and the University of Gothenburg, Gothenburg, Sweden}
\address{Hylleraas Centre for Quantum Molecular Sciences, Department of
Chemistry, University of Oslo, Oslo, Norway}
\address{Department of Computer Science, Oslo Metropolitan University,
Oslo, Norway}
\email{andre.laestadius@gu.se}
\date{}

\begin{document}
\begin{abstract}
The total-current Hohenberg--Kohn conjecture asserts that the ground-state
particle density and total current density of a many-electron system
determine the external scalar potential up to an additive constant and the
vector potential up to a gauge transformation. We disprove this conjecture
for two spinless fermions in three dimensions at full Coulomb coupling
with bounded, globally defined potentials.
For a fixed scalar potential, opposite nonzero magnetic fields yield
ground states with the same density and identically zero total current.
The proof starts from a
noninteracting Slater determinant in which the diamagnetic and
paramagnetic currents cancel pointwise. The zero-current condition is
then written as a fixed-point equation for the vector potential. Its
solution is continued to weak coupling by Leray--Schauder degree theory
and brought to unit coupling by Coulomb scaling.
\end{abstract}
\maketitle

\section{Introduction}\label{sec:intro}

\subsection{Background}

For a fixed interaction and in the absence of a magnetic field, the
Hohenberg--Kohn theorem states that the ground-state particle density
determines the external scalar potential up to an additive constant
\cite{HK}. In an external magnetic field, current-density functional
theory uses a second variable alongside the density. Vignale and Rasolt
developed a theory based on the
density and the paramagnetic current \cite{VR}, and Capelle and Vignale
showed that different external potentials can give the same values of
those two quantities \cite{CV}. The physical current, also called the
total current, has been proposed as the second variable instead
of the paramagnetic current
\cite{Diener,PenzII,Tellgren}. It is gauge invariant and contains a term
proportional to the vector potential itself. The \emph{total-current
Hohenberg--Kohn conjecture} asserts that the density and the physical
current together determine the scalar potential up to a constant and the
vector potential up to a gauge transformation \cite{LC}.

Diener proposed to reconstruct the external vector potential from the
density and physical current by a variational principle \cite{Diener}.
Tellgren et al.\ observed that Diener's proof assumes a strict inequality
where the variational argument gives only a nonstrict bound
\cite[Section~IV.C]{Tellgren}. Even for one electron, the Hohenberg--Kohn energy
functional of the density and physical current can attain its minimum at
a pair different from the ground-state density and current of the
prescribed potentials \cite{LB}. Laestadius, Penz and Tellgren showed that
Diener's variational principle need not reproduce the ground-state energy
or recover the external vector potential up to gauge
\cite[Propositions~2, 3 and~7]{LPT}. These results concern the
variational principle. They leave open whether the density and physical
current determine the potentials.

Some positive results are known. For a single spinless electron with
everywhere positive ground-state density, the density and physical current
determine the external potentials up to gauge \cite{LB2014,LC,Tellgren}.
For many-electron systems, a related result holds when
the magnetic field is prescribed. The ground-state density then determines
the scalar potential up to an additive constant \cite{GrayceHarris,LPT}.
Proofs based on unique continuation cover classes of many-body magnetic
Schr\"odinger operators \cite[Theorem~10]{LBP} and many-body Pauli
operators \cite[Theorem~2.5]{Garrigue}. Whether the density and physical
current together determine the external potentials for a many-electron
system was identified as an open question by Garrigue in 2020
\cite[Section~2.3.2]{Garrigue} and again by Penz et al.\ in 2023
\cite[Section~2]{PenzII}.

To disprove the total-current Hohenberg--Kohn conjecture, one needs two
Hamiltonians with different fields and exactly the same ground-state density
and physical current.
Laestadius and Csirik constructed such pairs in two settings \cite{LC}:
for two noninteracting spinless fermions with smooth bounded potentials in
the standard potential spaces \cite[Theorem~3.1(ii)]{LC}, and for
Coulomb-interacting fermions in a harmonic trap with opposite Dirac
monopole charges, where the monopole connections are defined on spatial
patches. This leaves the following question. For two Coulomb-interacting
fermions in a fixed bounded scalar potential, can distinct magnetic
fields, each described by a single continuous vector potential on all of
$\R^3$, give rise to the same ground-state density and physical current?
Theorem~\ref{thm:main} below shows that this is possible.

\subsection{Main result}

Let $\mathfrak H=\bigwedge^2 L^2(\R^3)$ be the Hilbert space of two
spinless fermions, which we also call electrons, with coordinates
$x,y\in\R^3$. In units with one-particle kinetic energy $-\Delta$,
consider
\begin{equation}\label{eq:H}
 H_\lambda(v,\A)=h_x+h_y+\frac{\lambda}{|x-y|}\quad\text{on }\mathfrak H,
 \qquad h=(-i\nabla+\A)^2+v .
\end{equation}
Here $h_x$ and $h_y$ denote the one-particle Hamiltonian $h$ acting on
the coordinate of the first and of the second electron, and
$\lambda\ge0$ is the strength of their Coulomb repulsion, with
$\lambda=0$ for the noninteracting system and $\lambda=1$ for unit
coupling, that is, for the full Coulomb interaction. For a normalized
state $\Psi\in\mathfrak H$, the particle density, the paramagnetic
current and the physical current are
\begin{equation}\label{eq:data}
\begin{aligned}
 \rho_\Psi(x)&=2\int_{\R^3}|\Psi(x,y)|^2\dd y,\qquad
 \jj_{\Psi,\A}=\jp_\Psi+\rho_\Psi\A,\\
 \jp_\Psi(x)&=2\,\im\int_{\R^3}
              \overline{\Psi(x,y)}\,\nabla_x\Psi(x,y)\dd y .
\end{aligned}
\end{equation}
The term $\rho_\Psi\A$ is the diamagnetic current. The gauge
transformation $\A\mapsto\A+\nabla\chi$ acts on the state by
multiplication by $e^{-i(\chi(x)+\chi(y))}$. It leaves the density, the
physical current and the distributional curl of $\A$ unchanged. We write
$C_0$ for continuous functions vanishing at infinity.

\begin{theorem}[Counterexample at unit Coulomb coupling]\label{thm:main}
There exist a real $v\in C^\infty(\R^3)\cap L^\infty(\R^3)$ and a real
$\A\in C_0(\R^3;\R^3)\cap L^3(\R^3;\R^3)$ with $\nabla\times\A\ne0$ in
distributions such that $H_1(v,\A)$ and $H_1(v,-\A)$ each have a simple
isolated ground state. The densities $\rho_\pm$ and the physical currents
$\jj_\pm$ of these two ground states satisfy, at every $x\in\R^3$,
\[
      \rho_+(x)=\rho_-(x)>0,\qquad \jj_+(x)=\jj_-(x)=0 .
\]
Thus Hohenberg--Kohn uniqueness for the density and physical current fails
in the standard potential classes $v\in L^{3/2}+L^\infty$ and
$\A\in(L^3+L^\infty)^3$, even among pairs of potentials with the same
$v$.
\end{theorem}

The vector potentials $\pm\A$ are not gauge equivalent, since their curls
are nonzero and opposite. The ground states are simple and isolated and
their density has no zeros, so the nonuniqueness is not caused by
degeneracy or by nodes of the density. The proof shows in addition that
$v$ and $\A$ are invariant under rotations about an axis, that $\A$ is
divergence free with $|\A(x)|\le C(1+|x|)^{-4}$, and that the densities
and currents are continuous.

\begin{remark}[One state suffices]\label{rem:conjugation}
Complex conjugation takes a ground state for $(v,\A)$ to one for
$(v,-\A)$. It preserves $\rho$ and reverses $\jj$. The substantive point
of Theorem~\ref{thm:main} is therefore the existence of a single
interacting ground state for which the diamagnetic and paramagnetic terms
cancel at every point while $\nabla\times\A\ne0$. For a single electron
with positive density, no such cancellation is possible, because the
magnetic field is then given by $\nabla\times(\jj/\rho)$
\cite[Eq.~(62)]{Tellgren}.
\end{remark}

\begin{remark}[Unit coupling]\label{rem:scaling}
The Coulomb potential is homogeneous of degree $-1$. A dilation of both
electron coordinates, combined with a rescaling of the external
potentials, therefore turns a zero-current ground state at any coupling
$\lambda>0$ into one at $\lambda=1$, and it preserves the potential
classes of Theorem~\ref{thm:main} (Step~5 in Section~\ref{sec:proof}).
\end{remark}

\begin{remark}[Potential spaces]\label{rem:spaces}
The potential classes in Theorem~\ref{thm:main} arise by duality in
current-density functional theory. For states of finite kinetic energy,
the particle density belongs to $X=L^1\cap L^3$ on $\R^3$ \cite{Lieb1983}.
Each component of the paramagnetic current belongs to $L^1$
\cite{Laestadius2014} and also to $L^{3/2}$ \cite{Compatibility}, giving
the current space $Y=(L^1\cap L^{3/2})^3$. The dual spaces are
$X^*=L^{3/2}+L^\infty$ and $Y^*=(L^3+L^\infty)^3$. The pair $(X,Y)$ is
called \emph{compatible}~\cite{Compatibility} because every $\rho\in X$
and $\A\in Y^*$ satisfy $|\A|^2\in X^*$ and $\rho\A\in Y$, by H\"older's
inequality and the interpolation $L^1\cap L^3\subset L^{3/2}$. The
property $|\A|^2\in X^*$ makes the diamagnetic energy
$\int_{\R^3}\rho|\A|^2\dd x$ finite. The property $\rho\A\in Y$ places the
physical current $\jp+\rho\A$ in the same space $Y$ as the paramagnetic
current. In Theorem~\ref{thm:main} the gauge-inequivalent
potential pairs $(v,\pm\A)\in X^*\times Y^*$ yield the same pair
$(\rho,0)\in X\times Y$.
\end{remark}

\subsection{Strategy of the proof}\label{sec:strategy}

By Remarks~\ref{rem:conjugation} and~\ref{rem:scaling}, the task is to
find, at some small coupling $\lambda>0$, a simple isolated ground state
with positive density and zero physical current in a nonzero magnetic
field.

\smallskip\noindent\emph{Fixed-point formulation.}
We use cylindrical coordinates $(r,\theta,z)$ and refer to the $z$-axis
($r=0$) simply as the axis. We take an axisymmetric scalar
potential $v=v(r,z)$ and an azimuthal vector potential $\A=a(r,z)\et$,
where $\et$ is the azimuthal unit vector and $a$ is the signed azimuthal
component of the vector potential. For a simple ground state of
$H_\lambda(v,a\et)$, rotation symmetry and a reflection symmetry combined
with complex conjugation make the radial and axial components of the
current vanish (Lemma~\ref{lem:symmetry}). The azimuthal component is
$j_\theta=j^{\rm p}_\theta+\rho a$. Wherever $\rho>0$, the physical
current therefore vanishes precisely when
\begin{equation}\label{eq:fixed-point}
  a=T_\lambda(v,a),\qquad T_\lambda(v,a)=-\frac{j^{\rm p}_\theta}{\rho}.
\end{equation}
Since $\rho$ and $j^{\rm p}_\theta$ depend on $a$ through the ground state
of $H_\lambda(v,a\et)$, \eqref{eq:fixed-point} is a fixed-point equation. We solve it in a
weighted space $\cA$ of continuous azimuthal components that vanish at infinity
(Section~\ref{sec:sectors}).

\smallskip\noindent\emph{Zero coupling.}
At $\lambda=0$ the ground state is the Slater determinant of the two
lowest orbitals of the one-particle Hamiltonian $h=(-i\nabla+a\et)^2+v$.
Lemma~\ref{lem:seed} provides a smooth bounded reference pair
$(v_*,a_*)$ for which these orbitals are $G=g(r,z)e^{-i\theta}$ and
$f(r,z)$. The orbital amplitudes $g$ and $f$ are real, and $G$ carries
angular momentum $-1$ about the $z$-axis. The determinant has density
$\rho_*=f^2+g^2$ and paramagnetic current $-g^2\et/r$.
The choice $a_*=g^2/(r(f^2+g^2))$ makes the diamagnetic current
$\rho_*a_*\et$ cancel it exactly.
Two fermions thus avoid the one-electron obstruction of
Remark~\ref{rem:conjugation} because the two orbitals carry different
angular momenta. The orbital $G$ lies below $f$ in energy. This ordering
is what allows $a_*$ to decay at infinity (Remark~\ref{rem:ordering}).

\smallskip\noindent\emph{The far field.}
To continue the fixed point $a_*$ to positive coupling, we need
$T_\lambda$ to be a compact map on $\cA$. Since $\rho(x)$ itself tends to
zero as $|x|\to\infty$, we must show that $|j^{\rm p}_\theta(x)|$ decays
faster than $\rho(x)$, uniformly in the potentials and in the coupling.
When one electron is at a distant point $x$, the other electron is left
in the same external potentials. We call it the \emph{residual ion}. Its
lowest-energy orbital is the ground-state orbital $G(y)$ of $h$. At each
$x$ we split the two-electron ground state as
$\Psi(x,y)=\phi(x)G(y)+u(x,y)$ with $u(x,\cdot)$ orthogonal to $G$. Since
$G$ carries the full azimuthal quantum number $-1$ of the two-electron
state, the coefficient $\phi$ of $G$ is independent of the azimuthal angle of $x$.
Hence only the remainder $u$, in which the ion is excited, contributes to
$j^{\rm p}_\theta$. The energy gap to the first excited ionic level makes
this remainder small. We show that both $\|u(x,\cdot)\|_{L^2}$ and
$\|\nabla_xu(x,\cdot)\|_{L^2}$ are $O(|x|^{-2})$ relative to $\phi(x)$,
the rate being set by the Coulomb coupling between the two components.
Since the current is quadratic in $u$, this gives
$|T_\lambda(v,a)(x)|=O(|x|^{-4})$ (Proposition~\ref{prop:compact}).

\smallskip\noindent\emph{Nondegeneracy and continuation.}
At zero coupling the map $T_0$ is explicit, and it is differentiable at
the reference pair with a compact derivative
(Proposition~\ref{prop:linear}). The linearization $I-D_aT_0$ of the
zero-current equation is therefore a Fredholm operator of index zero, but
it may have a nontrivial kernel. We therefore let the scalar potential
$v=v[a]$ vary with $a$ through finitely many compactly supported
perturbations of $v_*$, chosen so that $a\mapsto a-T_0(v[a],a)$ has an
invertible derivative at $a_*$ (Proposition~\ref{prop:range}). The
Leray--Schauder degree \cite{LS} of this map on a small ball about $a_*$
is then $+1$ or $-1$, and by the compactness and continuity of $T_\lambda$
in $a$ and $\lambda$ it does not change for small
$\lambda>0$. This gives a fixed point $a_\lambda$ in the ball, and hence a
ground state with zero physical current at coupling $\lambda$. We use the
degree rather than the implicit
function theorem because, for $\lambda>0$, we establish continuity and
compactness of $T_\lambda$ but not its differentiability.

\subsection{Organization and notation}

Section~\ref{sec:reference} introduces the reference determinant and the
fixed-point map. Section~\ref{sec:proof} states the three propositions
mentioned above and derives Theorem~\ref{thm:main} from them.
Sections~\ref{sec:linear}, \ref{sec:current} and~\ref{sec:range} prove
the propositions, and Appendix~\ref{app:reference} constructs the
reference orbitals.

Inner products are antilinear in the first entry. We write $\|\cdot\|_2$
for the $L^2$ norm when the domain is clear from the context. For a function of two
electron coordinates $(x,y)$, we write $\langle\cdot,\cdot\rangle_y$ and
$\|\cdot\|_{L^2_y}$ for the inner product and norm of $L^2(\R^3_y)$ at
fixed $x$. We write $B_R(x_0)$ for the open ball of radius $R$ about
$x_0$, with $B_R=B_R(0)$, and $\Omega_R=\{x\mid |x|>R\}$ for the exterior
of the closed ball, in whichever dimension is under consideration. For a
real function $w$ we set $w_\pm=\max\{\pm w,0\}$. The letters $c$ and $C$
denote positive constants whose values may change from line to line. From
Section~\ref{sec:stability} on, they are independent of the potentials and of
the coupling in the neighborhood of the reference pair under
consideration.
\section{The reference determinant and the fixed-point map}\label{sec:reference}

\subsection{Azimuthal vector potentials and angular sectors}\label{sec:sectors}

Let $(r,\theta,z)$ be cylindrical coordinates on $\R^3$ and let
$\Pi=[0,\infty)\times\R$ be the closed half-plane of pairs $(r,z)$. A
function on $\R^3$ is \emph{axisymmetric} if it is independent of
$\theta$. We identify such a function with a function on $\Pi$. We take
the scalar potential $v=v(r,z)$ to be axisymmetric and choose an azimuthal
vector potential $\A=a(r,z)\et$ with the same symmetry.

\smallskip\noindent\emph{The space of azimuthal components.}
Set $p(r)=r/\sqrt{1+r^2}$. We seek $a$ in the weighted space
\begin{equation}\label{eq:space}
  \cA=p\,C_0(\Pi;\R),\qquad \|a\|_{\cA}=\|a/p\|_\infty .
\end{equation}
Thus $a\in\cA$ means that $a/p$, defined for $r>0$, extends to a
continuous function on $\Pi$ that tends to zero as $r^2+z^2\to\infty$. We
denote the extension again by $a/p$. With this norm, $\cA$ is a Banach
space isometric to $C_0(\Pi)$. Since $p\le1$ and $p/r\le1$, we have
$\|a\|_\infty\le\|a\|_{\cA}$ and $\|a/r\|_\infty\le\|a\|_{\cA}$, so $a$
vanishes at least linearly at the axis. The vector potential $a\et$ therefore
extends continuously by zero to the axis, belongs to $C_0(\R^3;\R^3)$,
and is divergence free in distributions by axial symmetry. Every nonzero
$a\in\cA$ gives a nonzero magnetic field. Indeed, the circulation
of $a\et$ around the circle of radius $r$ about the axis at height $z$ is
$2\pi r\,a(r,z)$, whereas a continuous vector field on $\R^3$ with
vanishing distributional curl is a gradient and has zero circulation
around every closed curve. Hence
\begin{equation}\label{eq:circulation}
  \nabla\times(a\et)\ne0\ \text{ in distributions for every nonzero }
  a\in\cA .
\end{equation}

\smallskip\noindent\emph{Angular sectors.}
We write $L^\infty_{\mathrm{ax}}$ for the space of real axisymmetric
functions in $L^\infty(\R^3)$. For $v\in L^\infty_{\mathrm{ax}}$ and
$a\in\cA$, the one-particle Hamiltonian is
\[
  h=h_{v,a}=(-i\nabla+a\et)^2+v
   =-\Delta-\frac{2ia}{r}\,\partial_\theta+a^2+v ,
\]
where the second expression uses that $a\et$ is divergence free. The
operator $h$ is self-adjoint on $H^2(\R^3)$ and commutes with rotations
about the
$z$-axis, so its eigenfunctions can be sought separately in each angular
sector $m\in\mathbb Z$. A function in sector $m$ has the form
$e^{im\theta}w(r,z)$, and for $r>0$
\begin{equation}\label{eq:sector-operator}
 h\bigl(e^{im\theta}w\bigr)=e^{im\theta}h_m w,\qquad
 h_m=-\partial_r^2-r^{-1}\partial_r-\partial_z^2+v+(m/r+a)^2 .
\end{equation}
Only the sectors $m=0$ and $m=-1$ will carry occupied orbitals. Their
operators differ by a multiplication operator,
\begin{equation}\label{eq:sector-difference}
  h_{-1}=h_0+\frac{1-2ra}{r^2}.
\end{equation}

\smallskip\noindent\emph{Two scalar Schr\"odinger operators.}
The operator $h_0$ is the restriction of the Schr\"odinger operator
$-\Delta+v+a^2$ on $\R^3$ to axisymmetric functions. In the sector $m=-1$,
we write the orbital amplitude as $g=r\gt$. Lifting the equation for $\gt$
to five dimensions removes the centrifugal term $g/r^2$ in $h_{-1}g$.
With $r=|\xi|$, the lifted orbital amplitude is
\begin{equation}\label{eq:lift}
 \gt(\xi,z)=\frac{g(|\xi|,z)}{|\xi|},
 \qquad \xi\in\R^4\setminus\{0\},\quad z\in\R .
\end{equation}
After substitution, the radial derivatives and $g/r^2$ combine to give
$-r(\partial_r^2+3r^{-1}\partial_r)\gt$. The operator in parentheses is
the radial Laplacian in $\R^4$, so
\begin{equation}\label{eq:lifted-operator}
  h_{-1}g=r\,\bigl(-\Delta_{\R^5}+v+a^2-2a/r\bigr)\gt ,
\end{equation}
where $v$ and $a$ are evaluated at $(|\xi|,z)$. The potential
$v+a^2-2a/r$ is bounded because $a/r$ is. The squared $L^2$ norm and
kinetic energy of $\gt$ in $\R^5$ are $\pi$ times those of
$ge^{-i\theta}$ in $\R^3$. Indeed,
$\partial_rg=\gt+r\,\partial_r\gt$ gives
$\bigl(|\partial_rg|^2+|g|^2/r^2\bigr)r=|\partial_r\gt|^2r^3+\partial_r(r^2|\gt|^2)$,
and the last term integrates to zero for smooth $ge^{-i\theta}$ with compact
support, since $g=r\gt$. With the measures $2\pi r\dd r\dd z$ on $\R^3$ and
$2\pi^2r^3\dd r\dd z$ on $\R^5$, the map $ge^{-i\theta}\mapsto\gt/\sqrt{\pi}$
is therefore unitary onto the functions of $(|\xi|,z)$ and carries the
quadratic form of $h$ on the sector $m=-1$ to that of $-\Delta+v+a^2-2a/r$
on smooth compactly supported functions, which form a core for both forms.
In both sectors we are thus led to a Schr\"odinger operator $-\Delta+V$ on $\R^n$
with a bounded potential depending only on $(r,z)$, where
\begin{equation}\label{eq:effective-potential}
 (n,V)=\begin{cases}
 (3,\ v+a^2), & m=0,\\
 (5,\ v+a^2-2a/r), & m=-1 .
 \end{cases}
\end{equation}
Standard elliptic theory then applies to the lifted orbital amplitude $g/r$ up to the
axis. Note that $h$ itself is not a real operator, which is why its
ground state can lie in the sector $m=-1$. The two scalar operators
specified by \eqref{eq:effective-potential} are real, and their ground
states can be chosen strictly positive.

\subsection{The reference determinant}\label{sec:determinant}

The following lemma gives a smooth bounded reference pair
$(v_*,a_*\et)$ for which the Slater determinant of the two lowest
orbitals of $h_*=h_{v_*,a_*}$ is a ground state of two noninteracting
fermions with zero physical current.

\begin{lemma}[Reference orbitals]\label{lem:seed}
There exist $v_*\in L^\infty_{\mathrm{ax}}\cap C^\infty(\R^3)$ and an
azimuthal component $a_*$ on $\Pi$, with $a_*\et$ smooth and bounded on $\R^3$,
such that the following holds.
\begin{enumerate}[label=\textup{(\roman*)},leftmargin=*]
\item\label{part:seed-spectrum}
The two lowest points of the spectrum of $h_*$ are simple eigenvalues
$e_g<0$ and $0$. The rest of the spectrum lies in $[\Sigma_*,\infty)$ for
some $\Sigma_*>0$.
\item\label{part:seed-orbitals}
The normalized eigenfunctions are $G=g(r,z)e^{-i\theta}$ for $e_g$ and
$f=f(r,z)$ for $0$. Both $f$ and $g/r$ are positive up to the
axis.
\item\label{part:seed-properties}
With $q=g/f$, the reference pair has the following properties.
\begin{subequations}
\begin{alignat}{2}
 &\textnormal{Current cancellation} &\qquad&
 a_* = \frac{q^2}{r(1+q^2)} \label{eq:reference-amplitude}\\[2pt]
 &\textnormal{Exponential decay} &&
 f + \frac{q}{p} \le C e^{-c|x|} \label{eq:reference-decay}\\[2pt]
 &\textnormal{Mass difference} &&
 \int_{r<1} (g^2-f^2)\dd x > 0 \label{eq:reference-mass}
\end{alignat}
\end{subequations}
\item\label{part:seed-ratio}
There are parameters $\gamma,b,t>0$ such that $q(1,0)=\sqrt t$ and
\begin{align}
 \nabla_{r,z}\log q&=
   \left(\frac{\gamma(1-r^2)}{r\sqrt{r^2+\gamma^2}},\,-b\tanh(bz)\right),\label{eq:reference-ratio}\\
 e_g&=\frac{2\gamma}{\sqrt{1+\gamma^2}}+1-\frac{2t}{1+t}+b^2<0 .\notag
\end{align}
\end{enumerate}
\end{lemma}

The proof, an inverse construction that starts from a prescribed ratio
$q$, is given in Appendix~\ref{app:reference}. The
cancellation \eqref{eq:reference-amplitude} gives zero current at zero
coupling, as we show next. The decay \eqref{eq:reference-decay} controls
the far field in Propositions~\ref{prop:linear} and~\ref{prop:compact}.
The mass difference \eqref{eq:reference-mass} and the vector field
\eqref{eq:reference-ratio} enter only in Section~\ref{sec:range}. Note that
$a_*\in\cA$, since $a_*/p=(q/p)(q/r)/(1+q^2)$ by
\eqref{eq:reference-amplitude}, where $q/r=(g/r)/f$ is continuous on
$\Pi$ and $q/p$ decays by \eqref{eq:reference-decay}.

\smallskip\noindent\emph{Exact cancellation at zero coupling.}
At zero coupling the Hamiltonian \eqref{eq:H} is the sum $h_x+h_y$.
Since $G$ and $f$ are the two lowest orbitals of
$h_*$, their Slater determinant
\begin{equation}\label{eq:reference-determinant}
  \Psi_*=\frac{1}{\sqrt2}\bigl(f\otimes G-G\otimes f\bigr)
\end{equation}
is the ground state of $H_*=H_0(v_*,a_*\et)$ on $\mathfrak H$, with energy
$e_g+0$. Exciting the electron in $f$ while keeping $G$ occupied costs
the least energy, so the gap above $e_g$ in the spectrum of $H_*$ is the
distance from $0$ to the unoccupied spectrum of $h_*$, which is at least
$\Sigma_*$. The density and paramagnetic current of $\Psi_*$ are
\[
  \rho_*=f^2+g^2,\qquad
  \jp_*=\im\bigl(\overline{G}\,\nabla G\bigr)=-\frac{g^2}{r}\,\et .
\]
Only $G$ contributes to the current, because $f$ is real. The formula
for $\rho_*$ uses that both orbitals are normalized, which is why the
construction in Appendix~\ref{app:reference} (Section~\ref{app:axial}) must match their norms.
Substituting $q=g/f$ into \eqref{eq:reference-amplitude} gives
$\rho_*a_*=g^2/r$ for $r>0$. Thus the diamagnetic current $\rho_*a_*\et$ cancels $\jp_*$
pointwise, and $\jj_*=0$ also on the axis by continuity. The magnetic
field is nonzero by \eqref{eq:circulation}.

\begin{remark}[Why the orbital with angular momentum lies lowest]
\label{rem:ordering}
For any determinant of orbitals $ge^{-i\theta}$ and $f$, the vector
potential that cancels the current has azimuthal component
$a=q^2/(r(1+q^2))$ with $q=g/f$. It is close to
zero where $f$ dominates the density and close to $1/r$ where $g$
dominates. In Lemma~\ref{lem:seed} the orbital $f$ has the higher energy
and decays more slowly, so $q\to0$ at infinity and $a_*$ decays. With the
opposite ordering one would expect $q$ to grow at infinity, and the
component $a$ would approach $1/r$ at any fixed distance $r$ from
the axis, which does not vanish at infinity.
\end{remark}

\subsection{Perturbed ground states}\label{sec:stability}

To continue the cancellation to positive coupling we vary the azimuthal
component $a$ and the scalar potential $v$ near the reference pair. For
$v\in L^\infty_{\mathrm{ax}}$ and $a\in\cA$, define the perturbation size
\begin{equation}\label{eq:perturbation-size}
 s=s(v,a)=\|a-a_*\|_{\cA}+\|v-v_*\|_\infty .
\end{equation}

\begin{lemma}[Stability of the lowest levels]\label{lem:stability}
There are $s_0>0$ and $\lambda_0>0$ such that the following holds for all
$(v,a)$ with $s\le s_0$ and all $0\le\lambda\le\lambda_0$.
\begin{enumerate}[label=\textup{(\roman*)},leftmargin=*]
\item\label{part:stab-one}
The two lowest points of the spectrum of $h=h_{v,a}$ are simple
eigenvalues $e_1<e_2$ with $|e_1-e_g|+|e_2|\le Cs$, and the rest of the
spectrum lies above $\Sigma_*/2$. The normalized eigenfunctions can be
chosen as
\begin{equation}\label{eq:sector-orbitals}
 G_{v,a}(x)=g_{v,a}(r,z)e^{-i\theta},\qquad
 f_{v,a}(x)=f_{v,a}(r,z),
\end{equation}
with $f_{v,a}$ and $g_{v,a}/r$ positive up to the axis. They reduce to $G$
and $f$ at $(v_*,a_*)$. The eigenvalues and the eigenfunctions, as
elements of $H^2(\R^3)$, depend analytically on $(v,a)$.
\item\label{part:stab-two}
The lowest point $E$ of the spectrum of $H_\lambda(v,a\et)$ on
$\mathfrak H$ is a simple eigenvalue with $|E-e_g|\le C(s+\lambda)$, and
the rest of the spectrum lies above $E+\Sigma_*/2$. Its spectral
projection $P$ depends continuously on
$(v,a,\lambda)$ in the operator norm from $L^2(\R^6)$ to $H^2(\R^6)$.
\item\label{part:stab-state}
The normalized ground state of $H_\lambda(v,a\et)$
\begin{equation}\label{eq:phase}
  \Psi=\frac{P\Psi_*}{\|P\Psi_*\|_2}
\end{equation}
depends continuously on $(v,a,\lambda)$ in $H^2(\R^6)$. At $\lambda=0$ it
is the Slater determinant
$(f_{v,a}\otimes G_{v,a}-G_{v,a}\otimes f_{v,a})/\sqrt2$.
\end{enumerate}
\end{lemma}

We write
\begin{equation}\label{eq:neighborhood}
  \mathcal N=\bigl\{(v,a)\in L^\infty_{\mathrm{ax}}\times\cA \bigm|
     s(v,a)\le s_0\bigr\}
\end{equation}
for the neighborhood of the reference pair to which the lemma applies.
The choice \eqref{eq:phase} fixes the phase of the ground state by
positive overlap with $\Psi_*$. From now on, $\Psi$ always denotes this
state, and $\rho$ and $\jp$ denote its density and paramagnetic current.
At zero coupling,
\begin{equation}\label{eq:determinant-data}
  \rho=f_{v,a}^2+g_{v,a}^2,\qquad
  j^{\rm p}_\theta=-\frac{g_{v,a}^2}{r}\qquad(\lambda=0).
\end{equation}

\begin{proof}[Proof of Lemma~\ref{lem:stability}]
Write the perturbed Hamiltonian as $H_*+K$, where $H_*=h_*$ for one
particle and $H_*=H_0(v_*,a_*\et)$ for two particles.

\smallskip\noindent\emph{Step 1. Size of the perturbation.}
Since the vector potentials are divergence free, the one-particle
perturbation is
\[
 K_1=h_{v,a}-h_*=-2i(a-a_*)\et\cdot\nabla+(a^2-a_*^2)+(v-v_*).
\]
Thus $K=K_1$ for one particle. For two particles, \eqref{eq:H} gives
\[
 K=H_\lambda(v,a\et)-H_0(v_*,a_*\et)
   =(K_1)_x+(K_1)_y+\frac{\lambda}{|x-y|},
\]
where $(K_1)_x$ and $(K_1)_y$ act on the indicated electron coordinates.
The first-order term in $K_1$ has operator norm from $H^1$ to $L^2$ at
most $2\|a-a_*\|_\infty$. The multiplication terms $v-v_*$ and
$a^2-a_*^2$ are both $O(s)$ in $L^\infty$. For every two-particle
function $\Phi\in H^1(\R^6)$, Hardy's inequality in $y$ with singularity
at $x$, followed by integration in $x$, gives
\begin{equation}\label{eq:hardy}
  \bigl\||x-y|^{-1}\Phi\bigr\|_{L^2(\R^6)}
  \le2\|\nabla_y \Phi\|_{L^2(\R^6)} .
\end{equation}
Thus the operator norm of $K$ from $H^1$ to $L^2$ is $O(s)$ for one
particle and $O(s+\lambda)$ for two particles. In particular the
perturbed Hamiltonians are self-adjoint on $H^2$ by the Kato--Rellich
theorem \cite[Theorem~V.4.3]{Kato}.

\smallskip\noindent\emph{Step 2. Spectral projections.}
For the one-particle Hamiltonian, choose separate circles around the
reference eigenvalues $e_g$ and $0$. For the two-particle Hamiltonian,
choose a circle around the reference ground-state energy $e_g$ of
$\Psi_*$. In each case take the circle small enough to exclude the rest
of the spectrum of $H_*$. The reference resolvent $(\zeta-H_*)^{-1}$ is
uniformly bounded from $L^2$ to $H^2$ for $\zeta$ on the circle. For small
$s$ and $\lambda$ we therefore have
$\sup_\zeta\|K(\zeta-H_*)^{-1}\|_{L^2\to L^2}<1$, so the perturbed
resolvent has the convergent Neumann series
$(\zeta-H_*-K)^{-1}=(\zeta-H_*)^{-1}\sum_{n\ge0}(K(\zeta-H_*)^{-1})^n$.
For each of these circles, integrating the Neumann series term by term
counterclockwise and dividing by $2\pi i$ gives a power series for the
corresponding spectral projection \cite[Theorem~VII.1.7]{Kato}.
Thus the projection depends analytically on $K$ in the operator norm from
$L^2$ to $H^2$. By continuity its rank remains one, so each circle
contains exactly one simple eigenvalue of the perturbed Hamiltonian and no
other point of its spectrum. For one particle, $K$ is a quadratic
polynomial in $(v-v_*,a-a_*)$, so the two projections are analytic
functions of $(v,a)$.

\smallskip\noindent\emph{Step 3. Position in the spectrum.}
For $\Phi\in H^1$, Step~1 gives
$|\langle \Phi,K\Phi\rangle|\le Cs\|\Phi\|_{H^1}^2$ for one particle and
$|\langle \Phi,K\Phi\rangle|\le C(s+\lambda)\|\Phi\|_{H^1}^2$ for two
particles. Since the reference potentials are bounded,
$\|\Phi\|_{H^1}^2\le2\langle\Phi,(H_*+C_*)\Phi\rangle$ for a suitable
constant $C_*$. Hence $\pm K\le\epsilon\,(H_*+C_*)$ as quadratic forms,
with $\epsilon=Cs$ for one particle and $\epsilon=C(s+\lambda)$ for two
particles, and by the min--max principle \cite[Theorems~XIII.1 and~XIII.2]{RS4}
the $j$th variational level of $H_*+K$ differs from the $j$th level
$\mu_j^*$ of $H_*$ by at most $\epsilon\,(\mu_j^*+C_*)$. For the
one-particle Hamiltonian $h_*=h_{v_*,a_*}$, the first two levels are
$e_g$ and $0$, and the third is at least $\Sigma_*$. For the two-particle
Hamiltonian $H_0(v_*,a_*\et)$ on $\mathfrak H$, the first level is $e_g$,
and the second is at least $e_g+\Sigma_*$. Hence, for small $s$ and
$\lambda$, the eigenvalues near
$e_g$ and $0$ remain the first and second one-particle levels, and the
eigenvalue near $e_g$ remains the two-particle ground-state energy, with
the remaining spectrum separated as stated. The same bound gives
$|e_1-e_g|+|e_2|\le Cs$ and $|E-e_g|\le C(s+\lambda)$.

\smallskip\noindent\emph{Step 4. Sectors and positivity.}
Rotations about the $z$-axis commute with $h$ and hence with its two
rank-one spectral projections. Each eigenfunction therefore lies in a
single angular sector, which by continuity is that of the reference
orbital. By Step~3, $e_2$ is the lowest point of the spectrum of $h$ in
the sector $m=0$. The other sectors of $-\Delta+v+a^2$ on $\R^3$ carry the
additional term $m^2/r^2\ge0$, so $e_2$ is also the lowest point of the
spectrum of this Schr\"odinger operator. In the same way, the lift shows
that $e_1$ is the lowest point of the spectrum of $-\Delta+V$ on $\R^5$
with $V$ as in \eqref{eq:effective-potential}. If $\psi$ is a real
eigenfunction at the bottom of the spectrum of such an operator, then
$|\psi|$ has the same energy and is again an eigenfunction, and the
Harnack inequality \cite[Theorem~8.20]{GT} makes $|\psi|$ strictly
positive. Hence $\psi$ has no zeros, and we may take $f_{v,a}>0$ on $\R^3$
and $\gt_{v,a}>0$ on $\R^5$. Since the reference orbital amplitudes are positive
as well, $\langle f,f_{v,a}\rangle>0$ and $\langle G,G_{v,a}\rangle>0$.
Thus $f_{v,a}$ and $G_{v,a}$ are the normalized images of $f$ and $G$
under the two projections of Step~2, and
$e_2=\langle f_{v,a},hf_{v,a}\rangle$ and
$e_1=\langle G_{v,a},hG_{v,a}\rangle$. This gives the analytic dependence
in \ref{part:stab-one}.

\smallskip\noindent\emph{Step 5. The ground state.}
By Step~2 the map $(v,a,\lambda)\mapsto P\Psi_*$ is continuous into
$H^2(\R^6)$, which gives the continuity of $\Psi$. At $\lambda=0$ the
ground-state eigenspace is spanned by the Slater determinant of the two
lowest
orbitals of $h$. Its inner product with $\Psi_*$ equals
$\langle f,f_{v,a}\rangle\langle G,G_{v,a}\rangle>0$, so it coincides
with \eqref{eq:phase}.
\end{proof}

\subsection{Symmetries and the fixed-point map}\label{sec:symmetry}

We now show that it suffices to cancel the azimuthal component of the
current. Let $\sigma(r,\theta,z)=(r,-\theta,z)$ and define the antiunitary
map $\mathcal S$ by
$(\mathcal S\Phi)(x,y)=\overline{\Phi(\sigma x,\sigma y)}$. We write
$L_z=-i\partial_\theta$ for the angular momentum about the $z$-axis, with
a subscript $x$ or $y$ indicating the electron on which it acts.

\begin{lemma}[Symmetries of the ground state]\label{lem:symmetry}
Let $(v,a)\in\mathcal N$ and $0\le\lambda\le\lambda_0$. The ground state
$\Psi$ in \eqref{eq:phase} satisfies
\begin{equation}\label{eq:symmetries}
  (L_{z,x}+L_{z,y})\Psi=-\Psi,\qquad \mathcal S\Psi=\Psi .
\end{equation}
The cylindrical components of its paramagnetic current are independent
of $\theta$, and $j^{\rm p}_r=j^{\rm p}_z=0$. Consequently the physical
current is purely azimuthal,
\begin{equation}\label{eq:azimuthal-current}
  \jj_{\Psi,a\et}=\bigl(j^{\rm p}_\theta+\rho a\bigr)\et .
\end{equation}
\end{lemma}

\begin{proof}
Rotating both electrons about the $z$-axis preserves the Hamiltonian and
therefore commutes with $P$. A rotation by an angle $\theta_0$ multiplies
$G$ by the constant phase $e^{i\theta_0}$ and leaves $f$ unchanged, so
it multiplies $\Psi_*$, and by \eqref{eq:phase} also $\Psi$, by
$e^{i\theta_0}$. Differentiating at $\theta_0=0$ gives the first
identity in \eqref{eq:symmetries}. The constant phase cancels in
\eqref{eq:data}, so the cylindrical components of the current are
independent of $\theta$.

The reflection $\sigma$ alone takes $a\et$ to $-a\et$ and thus $h_{v,a}$
to $h_{v,-a}$, and so does complex conjugation. Together they preserve
$h_{v,a}$. Reflecting both electrons also preserves their distance. Thus
$\mathcal S$ commutes with the Hamiltonian and with $P$. It fixes both
reference orbitals $f$ and $ge^{-i\theta}$ and hence their determinant
$\Psi_*$. By \eqref{eq:phase}, $\mathcal S\Psi=\Psi$.

The radial and axial derivatives $\partial_r$ and $\partial_z$ commute
with reflection. By $\mathcal S\Psi=\Psi$, evaluating the current at
$\sigma x$ and changing the integration variable from $y$ to $\sigma y$
conjugates both integrals
$\int\overline{\Psi}\,\partial_r\Psi\dd y$ and
$\int\overline{\Psi}\,\partial_z\Psi\dd y$.
Taking imaginary parts in \eqref{eq:data} shows that $j^{\rm p}_r$ and
$j^{\rm p}_z$ change sign under $\theta\mapsto-\theta$. Since both
components are independent of $\theta$, they vanish. The diamagnetic term
$\rho\A=\rho a\et$ is purely azimuthal, which gives
\eqref{eq:azimuthal-current}.
\end{proof}

By \eqref{eq:azimuthal-current}, the physical current vanishes at a
point with $\rho>0$ if and only if $a=-j^{\rm p}_\theta/\rho$ there. This
is the fixed-point equation \eqref{eq:fixed-point}. For
$(v,a)\in\mathcal N$ and $0\le\lambda\le\lambda_0$ we define
$T_\lambda(v,a)=-j^{\rm p}_\theta/\rho$ as a function of $(r,z)$ wherever
$\rho>0$. Proposition~\ref{prop:compact} will show that $\rho>0$
everywhere and that $T_\lambda(v,a)$ belongs to $\cA$. At zero coupling,
\eqref{eq:determinant-data} gives the explicit formula
\begin{equation}\label{eq:T0}
 T_0(v,a)=\frac{q_{v,a}^2}{r\bigl(1+q_{v,a}^2\bigr)},
 \qquad q_{v,a}=\frac{g_{v,a}}{f_{v,a}} ,
\end{equation}
and \eqref{eq:reference-amplitude} states that $T_0(v_*,a_*)=a_*$.
\section{Three propositions and the proof of the main theorem}\label{sec:proof}

We state the three properties of the map $T_\lambda$ on which the
continuation rests and derive Theorem~\ref{thm:main} from them. They are
proved in Sections~\ref{sec:linear}--\ref{sec:range}. We take $s_0$ and
$\lambda_0$ small enough that Lemma~\ref{lem:stability} and the estimates
below hold simultaneously.

\subsection{Properties of the fixed-point map}

The first proposition concerns zero coupling, where $T_0$ is given by
\eqref{eq:T0}.

\begin{proposition}[Linearization at zero coupling]\label{prop:linear}
\leavevmode
\begin{enumerate}[label=\textup{(\roman*)},leftmargin=*]
\item\label{part:linear-derivative}
The map $T_0$ takes $\mathcal N$ into $\cA$. It is Fr\'echet
differentiable at $(v_*,a_*)$, and its derivative
$DT_0(v_*,a_*)\colon L^\infty_{\mathrm{ax}}\times\cA\to\cA$ is compact.
\item\label{part:linear-decay}
The bound $g_{v,a}(x)\le Ce^{-c|x|}$ holds with constants $C,c>0$
independent of $(v,a)\in\mathcal N$.
\end{enumerate}
\end{proposition}

Part~\ref{part:linear-decay} is an input to the next proposition. It
controls the Coulomb coupling to excited ionic states when one electron
is far from the origin.

\begin{proposition}[Decay and compactness of the fixed-point map]
\label{prop:compact}
For all $(v,a)\in\mathcal N$ and $0\le\lambda\le\lambda_0$ the following
holds.
\begin{enumerate}[label=\textup{(\roman*)},leftmargin=*]
\item\label{part:compact-density}
The map $x\mapsto\Psi(x,\cdot)$ is continuously differentiable from $\R^3$
into $L^2(\R^3_y)$, so that $\rho$ and $\jp$ are continuous. Moreover,
$\rho$ is strictly positive everywhere.
\item\label{part:compact-decay}
The function $T_\lambda(v,a)$ belongs to $\cA$ and satisfies
\begin{equation}\label{eq:T-decay}
  \frac{|T_\lambda(v,a)(x)|}{p(r)}\le\frac{C}{(1+|x|)^{4}}
  \qquad(x\in\R^3).
\end{equation}
\item\label{part:compact-map}
The map $(v,a,\lambda)\mapsto T_\lambda(v,a)$ is continuous from
$\mathcal N\times[0,\lambda_0]$ into $\cA$, and its image is relatively
compact in $\cA$.
\end{enumerate}
\end{proposition}

Relative compactness in $\cA$ means that every sequence
$T_{\lambda_n}(v_n,a_n)$ of outputs has a subsequence that, after
division by $p$, converges uniformly on $\Pi$, up to the axis. We verify
it through the
Arzel\`a--Ascoli theorem: \emph{a bounded subset of $C_0(\Pi)$ is
relatively compact if it is equicontinuous on compact subsets of $\Pi$
and uniformly small at infinity.}

The third proposition concerns the linearized problem. Put
\begin{equation}\label{eq:J0}
  J_0(v,a)=a-T_0(v,a),\qquad L_*=D_aJ_0(v_*,a_*)=I-D_aT_0(v_*,a_*) .
\end{equation}
By Proposition~\ref{prop:linear}\ref{part:linear-derivative}, $L_*$ is
the identity minus a compact operator on $\cA$, hence Fredholm of index
zero. Its range is closed and can miss finitely many directions. We write
$C^\infty_{c,\mathrm{ax}}$ for the smooth, compactly supported, real
axisymmetric functions on $\R^3$.

\begin{proposition}[Range of the magnetic and scalar variations]
\label{prop:range}
At $(v_*,a_*)$ the ranges of the magnetic and of the scalar variations
together span $\cA$,
\[
  L_*\cA+D_vJ_0(v_*,a_*)\bigl[C^\infty_{c,\mathrm{ax}}\bigr]=\cA .
\]
\end{proposition}

\subsection{The degree argument}

We use three standard properties of the Leray--Schauder degree \cite{LS}; see also \cite[Sections~8.3, 8.4 and~8.6]{Deimling}.
Let $\mathcal B$ be an open ball in a Banach space, and let
$F=I-\mathcal C$, where $\mathcal C$ is continuous on
$\overline{\mathcal B}$ and has relatively compact image.
If $F$ has no zero on $\partial\mathcal B$, then
$\deg(F,\mathcal B,0)$ is an integer. It is constant along every family
$F_\tau=I-\mathcal C_\tau$, $0\le\tau\le1$, of such maps for which
$(\tau,a)\mapsto\mathcal C_\tau(a)$ is continuous on
$[0,1]\times\overline{\mathcal B}$ with relatively compact image
and for which no $F_\tau$ has a zero on $\partial\mathcal B$
(homotopy invariance). If the
degree is nonzero, then $F$ has a zero in $\mathcal B$. If $F$ is affine
with invertible linear part and its zero lies in $\mathcal B$, then the
degree is $+1$ or $-1$.

\begin{proof}[Proof of Theorem~\ref{thm:main}]
All derivatives below are taken at the reference pair $(v_*,a_*)$.

\smallskip\noindent\emph{Step 1. A scalar potential that depends on $a$.}
Let $N=\dim\ker L_*$, which equals the codimension of $L_*\cA$. Choose a
closed subspace $\cA_1$ such that $\cA=\ker L_*\oplus\cA_1$, and let
$\beta_1,\dots,\beta_N$ be a basis of $\ker L_*$. By Proposition~\ref{prop:range}
there are $w_1,\dots,w_N\in C^\infty_{c,\mathrm{ax}}$ such that the
classes of $D_vJ_0[w_1],\dots,D_vJ_0[w_N]$ form a basis of the quotient
$\cA/L_*\cA$. Let $M\colon\cA\to C^\infty_{c,\mathrm{ax}}$ be the linear
map with $M\beta_j=w_j$ and $M=0$ on $\cA_1$. It has finite rank and is
bounded from $\cA$ to $L^\infty$, and $D_vJ_0\,M$ maps $\ker L_*$
isomorphically onto $\cA/L_*\cA$ after taking the quotient. Put
\begin{equation}\label{eq:F}
        v[a]=v_*+M(a-a_*),\qquad F_\lambda(a)=a-T_\lambda(v[a],a).
\end{equation}
Since $s(v[a],a)\le(1+\|M\|)\|a-a_*\|_{\cA}$, the pair $(v[a],a)$ lies in
$\mathcal N$ whenever $\|a-a_*\|_{\cA}$ is small. By the chain rule and
Proposition~\ref{prop:linear}\ref{part:linear-derivative}, $F_0$ is
Fr\'echet differentiable at $a_*$ with $DF_0(a_*)=L_*+D_vJ_0\,M$. This
operator is injective. Indeed, if $(L_*+D_vJ_0\,M)\beta=0$ with
$\beta=\beta'+\beta''$, $\beta'\in\ker L_*$ and $\beta''\in\cA_1$, then
$D_vJ_0\,M\beta'=-L_*\beta''$ lies in $L_*\cA$, so $\beta'=0$ by the
choice of $M$, and then $L_*\beta''=0$ gives $\beta''=0$. Being a
finite-rank perturbation of $L_*$, the operator $DF_0(a_*)$ is the
identity minus a compact operator. Since it is injective, it is
invertible by the Fredholm alternative.

\smallskip\noindent\emph{Step 2. The degree at zero coupling.}
Let $\mathcal B$ be the open ball of radius $\varepsilon>0$ about $a_*$ in
the space $\cA$ of azimuthal components. We fix $\varepsilon$ so small that three
conditions hold. First, $(v[a],a)\in\mathcal N$ for all
$a\in\overline{\mathcal B}$. By
Proposition~\ref{prop:compact}\ref{part:compact-map}, the map
$(a,\lambda)\mapsto T_\lambda(v[a],a)$ is then jointly continuous on
$\overline{\mathcal B}\times[0,\lambda_0]$ with relatively compact image
in $\cA$. Second, $\varepsilon<\|a_*\|_{\cA}$, so that every
$a\in\overline{\mathcal B}$ is nonzero and the curl of $a\et$ is nonzero
by \eqref{eq:circulation}. Third, the straight homotopy from $F_0$ to its
linearization $a\mapsto DF_0(a_*)(a-a_*)$ has no zero on
$\partial\mathcal B$. This is possible because $F_0(a_*)=0$, the
differentiability remainder of $F_0$ at $a_*$ is $o(\|a-a_*\|_{\cA})$,
and $\|DF_0(a_*)\beta\|_{\cA}\ge c\|\beta\|_{\cA}$ by Step~1. Homotopy
invariance therefore gives $\deg(F_0,\mathcal B,0)=\pm1$, the degree of
the invertible linearization.

\smallskip\noindent\emph{Step 3. Small positive coupling.}
Suppose there were boundary fixed points
$a_n=T_{\lambda_n}(v[a_n],a_n)$, $a_n\in\partial\mathcal B$, with
$\lambda_n\downarrow0$. Since each $a_n$ is a value of the map in Step~2,
a subsequence would converge in $\cA$ to some $a\in\partial\mathcal B$.
Joint continuity would then give $a=T_0(v[a],a)$, contradicting the
absence of zeros of $F_0$ on $\partial\mathcal B$. Thus, after decreasing
$\lambda_0$, the map $F_\lambda$ has no zero on $\partial\mathcal B$ for
$0\le\lambda\le\lambda_0$. By homotopy invariance in $\lambda$,
$\deg(F_\lambda,\mathcal B,0)=\deg(F_0,\mathcal B,0)\ne0$, so $F_\lambda$
has a zero $a_\lambda\in\mathcal B$ for each $0<\lambda\le\lambda_0$.

\smallskip\noindent\emph{Step 4. A zero-current ground state at small
coupling.}
Fix one such $\lambda$ and set $v_\lambda=v[a_\lambda]$ and
$\A_\lambda=a_\lambda\et$. By Lemma~\ref{lem:stability}, the ground state
$\Psi$ of $H_\lambda(v_\lambda,\A_\lambda)$ is simple and isolated, and
Proposition~\ref{prop:compact}\ref{part:compact-density} gives $\rho>0$
everywhere. The physical current is purely azimuthal by
\eqref{eq:azimuthal-current}, and its azimuthal component
$j^{\rm p}_\theta+\rho a_\lambda
 =\rho\,(a_\lambda-T_\lambda(v_\lambda,a_\lambda))$ vanishes for $r>0$ by
the fixed-point equation. Since $\rho$, $\jp$ and $\A_\lambda$ are
continuous, $\jj=0$ everywhere, including the axis. The scalar potential
$v_\lambda$ is smooth and bounded, because $v_*$ is and $M$ takes values
in $C^\infty_{c,\mathrm{ax}}$. The vector potential is continuous and
vanishes at infinity because $a_\lambda\in\cA$. The fixed-point equation
and \eqref{eq:T-decay} give $|\A_\lambda(x)|\le C(1+|x|)^{-4}$, so
$\A_\lambda\in C_0\cap L^3$. Its curl is nonzero by the choice of
$\varepsilon$.

\smallskip\noindent\emph{Step 5. Unit coupling and the opposite field.}
Define the unitary dilation $\mathcal U_\lambda$ on $\mathfrak H$ by
$(\mathcal U_\lambda\Phi)(x,y)=\lambda^{-3}\Phi(x/\lambda,y/\lambda)$ and
set
\[
 v(x)=\lambda^{-2}v_\lambda(x/\lambda),\qquad
 \A(x)=\lambda^{-1}\A_\lambda(x/\lambda).
\]
Then
$\mathcal U_\lambda^*\,H_1(v,\A)\,\mathcal U_\lambda
 =\lambda^{-2}H_\lambda(v_\lambda,\A_\lambda)$
by homogeneity of the Coulomb interaction. The dilation preserves
antisymmetry and the simplicity of the ground state. The spectral gap
is multiplied by $\lambda^{-2}$ and therefore remains positive. The rescaled
potentials belong to the same classes as $v_\lambda$ and $\A_\lambda$.
The ground state $\mathcal U_\lambda\Psi$ of $H_1(v,\A)$ has density
$\lambda^{-3}\rho(x/\lambda)>0$ and physical current
$\lambda^{-4}\jj(x/\lambda)=0$. By Remark~\ref{rem:conjugation}, its
complex conjugate is the ground state of $H_1(v,-\A)$, with the same
density and zero physical current. The curl of $\A$ is nonzero because
that of $\A_\lambda$ is.
\end{proof}
\section{Dependence of the two orbitals on the potentials}\label{sec:linear}

In this section we prove Proposition~\ref{prop:linear}. By \eqref{eq:T0},
the map $T_0$ depends on the potentials through the quotient
$q_{v,a}=g_{v,a}/f_{v,a}$. Since the reference denominator $f(x)$ tends to
zero as $|x|\to\infty$, even small absolute changes in the orbitals can
have a large effect on their quotient. We therefore need a
\emph{relative} estimate for each orbital up to infinity
(Lemma~\ref{lem:log}).

\subsection{The scalar problems}

We treat the sectors $m=0$ and $m=-1$ together, using the two scalar
Schr\"odinger operators of Section~\ref{sec:sectors}. Let $n$ and $V$ be
as in \eqref{eq:effective-potential}. Let $\psi_{v,a}$ denote the orbital
amplitude $f_{v,a}$ on $\R^3$ in the sector $m=0$ and the lifted amplitude
$\gt_{v,a}$ on $\R^5$ in the sector $m=-1$, and let $e$ be the
corresponding eigenvalue, $e_2$ or $e_1$. We write $V_*$, $\psi_*$ and
$e_*$ for these quantities at the reference pair, so that
$(\psi_*,e_*)=(f,0)$ for $m=0$ and $(\psi_*,e_*)=(\gt,e_g)$ for $m=-1$. By
Lemma~\ref{lem:stability} and \eqref{eq:lifted-operator},
\begin{equation}\label{eq:scalar-equation}
  (-\Delta+V-e)\,\psi_{v,a}=0\quad\text{on }\R^n,
  \qquad \|V-V_*\|_\infty+|e-e_*|\le Cs ,
\end{equation}
and $\psi_{v,a}>0$. The bound on $V-V_*$ uses $\|a-a_*\|_\infty\le s$ and
$\|(a-a_*)/r\|_\infty\le s$. In either sector, $e_*$ is the lowest point
of the spectrum of $-\Delta+V_*$ on functions of $(r,z)$, and the rest of
the spectrum on such functions lies above $e_*+\Sigma_*$, by
Lemma~\ref{lem:seed}\ref{part:seed-spectrum}.

The comparison arguments below use the following principle on exterior
domains. Recall that $\Omega_R=\{x\in\R^n\mid |x|>R\}$.

\begin{lemma}[Exterior comparison]\label{lem:comparison}
Let $\mathcal V\in L^\infty(\Omega_R)$ be real and suppose that, for some
$\kappa>0$,
\begin{equation}\label{eq:form-bound}
 \int_{\Omega_R}\bigl(|\nabla w|^2+\mathcal V|w|^2\bigr)\dd x
 \ge \kappa\,\|w\|_{L^2(\Omega_R)}^2 \qquad \text{for all }w\in H^1_0(\Omega_R).
\end{equation}
Let $w\in H^1(\Omega_R)$ be real with $w_-\in H^1_0(\Omega_R)$, and suppose
that $(-\Delta+\mathcal V)w\ge-\mathcal F$ in distributions on $\Omega_R$ for some
$0\le\mathcal F\in L^2(\Omega_R)$. Then
$\kappa\|w_-\|_{L^2(\Omega_R)}\le\|\mathcal F\|_{L^2(\Omega_R)}$. In particular
$w\ge0$ if $\mathcal F=0$.
\end{lemma}

\begin{proof}
Since $w_-\in H^1_0(\Omega_R)$ is nonnegative, we may use it to test the
differential inequality. On $\{w<0\}$ we have $w=-w_-$, so testing gives
\[
  \int_{\Omega_R}\bigl(|\nabla w_-|^2+\mathcal V|w_-|^2\bigr)\dd x
  \le \int_{\Omega_R}\mathcal Fw_-\,\dd x .
\]
Applying the lower bound \eqref{eq:form-bound} on the left and
Cauchy--Schwarz on the right yields
\[
  \kappa\|w_-\|_{L^2(\Omega_R)}^2
  \le \int_{\Omega_R}\mathcal Fw_-\,\dd x
  \le \|\mathcal F\|_{L^2(\Omega_R)}\,\|w_-\|_{L^2(\Omega_R)} .
\]
If $w_-\ne0$, dividing by $\|w_-\|_{L^2(\Omega_R)}$ gives the claimed
estimate. If $w_-=0$, the estimate holds immediately.
\end{proof}

We call the left-hand side of \eqref{eq:form-bound} the exterior
Dirichlet form of $-\Delta+\mathcal V$.

\begin{lemma}[Exterior coercivity]\label{lem:exterior}
In each of the sectors $m=0$ and $m=-1$, there exist $R_0>0$ and $c_1>0$
such that
\eqref{eq:form-bound} holds with $\mathcal V=V_*-e_*$ and $\kappa=c_1$ for
every
$R\ge R_0$.
\end{lemma}

\begin{proof}
First take a normalized $w\in H^1_0(\Omega_R)$ depending only on $r$ and
$z$, and extend it by zero inside the ball. Its overlap in absolute value
with the normalized reference orbital is at most
$\|\psi_*\|_{L^2(\Omega_R)}/\|\psi_*\|_2$, which tends to zero as
$R\to\infty$. The component orthogonal to $\psi_*$ therefore has squared
norm at least $1/2$ for all sufficiently large $R$, and the spectral gap
gives the bound with $c_1=\Sigma_*/2$.

For a general $w\in H^1_0(\Omega_R)$, let $\bar w(r,z)$ be the root mean
square of $w(r\omega,z)$ over the unit vectors $\omega$ perpendicular to
the axis, that is, over the circle for $n=3$ and over the sphere
$\mathbb S^3\subset\R^4$ for $n=5$. Then $\bar w\in H^1_0(\Omega_R)$
depends only on $(r,z)$. It has the same $L^2$ norm as $w$ and, since
$V_*$ depends only on $(r,z)$, the same potential energy. By the
Cauchy--Schwarz inequality, $|\nabla\bar w|^2$ is at most the angular
average of $|\nabla w|^2$. The lower bound for $\bar w$ therefore holds
for $w$.
\end{proof}

\begin{lemma}[Local dependence]\label{lem:local}
In either sector, let $\dot\psi=\dot\psi[w,\beta]$ denote the derivative
of the map $(v,a)\mapsto\psi_{v,a}\in L^2(\R^n)$ at $(v_*,a_*)$ in the
direction $(w,\beta)\in L^\infty_{\mathrm{ax}}\times\cA$. For every
radius $L>0$, there is a constant $C_{L}$ such that, for all
$(v,a)\in\mathcal N$ and all directions $(w,\beta)$,
\begin{align}
 \bigl\|\psi_{v,a}-\psi_*-\dot\psi[v-v_*,a-a_*]\bigr\|_{C^1(\overline{B_{L}})}
   &\le C_{L} s^2, \label{eq:local-remainder}\\
 \bigl\|\dot\psi[w,\beta]\bigr\|_{C^1(\overline{B_{L}})}
   &\le C_{L}\bigl(\|w\|_\infty+\|\beta\|_{\cA}\bigr).
   \label{eq:local-linearized}
\end{align}
\end{lemma}

\begin{proof}
By Lemma~\ref{lem:stability}\ref{part:stab-one} and the norm identity for
the lift, the orbital $\psi_{v,a}\in L^2(\R^n)$ and its eigenvalue depend
analytically on $(v,a)$. Subtracting the reference eigenvalue equation
from the perturbed one in \eqref{eq:scalar-equation} gives
\[
 (-\Delta+V_*-e_*)(\psi_{v,a}-\psi_*)
    =\bigl[(e-e_*)-(V-V_*)\bigr]\psi_{v,a} .
\]
Both the eigenvalue shift $e-e_*$ and the potential change $V-V_*$ are
$O(s)$, the latter in $L^\infty$. Differentiating
\eqref{eq:scalar-equation} at the reference pair gives the linearized
equation
\begin{equation}\label{eq:linearized-scalar}
 (-\Delta+V_*-e_*)\,\dot\psi=(\dot e-\dot V)\,\psi_* ,
\end{equation}
where $\dot e$ is the derivative of the eigenvalue, $\dot V=w+2a_*\beta$
for $m=0$ and $\dot V=w+2(a_*-1/r)\beta$ for $m=-1$. Thus
$|\dot e|+\|\dot V\|_\infty\le C(\|w\|_\infty+\|\beta\|_{\cA})$. Since $V$
is a quadratic polynomial in $a$ and $e$ is analytic, the remainder
$\psi_{v,a}-\psi_*-\dot\psi[v-v_*,a-a_*]$ solves the same equation with a
source that is an $O(s)$ coefficient times $\psi_{v,a}-\psi_*$ plus an
$O(s^2)$ coefficient times $\psi_*$. In these scalar equations, interior
$W^{2,2}$ estimates followed by $W^{2,p}$ estimates \cite{GT} upgrade the
analytic $L^2$ expansion to the $C^1$ norm on unit balls, in dimensions
three and five. Iterating on smaller balls gives
\eqref{eq:local-remainder} from the remainder equation and
\eqref{eq:local-linearized} from \eqref{eq:linearized-scalar}.
\end{proof}

\subsection{A relative estimate up to infinity}

\begin{lemma}[Logarithmic comparison]\label{lem:log}
In each of the sectors $m=0$ and $m=-1$, there is a constant $C$ such
that, for all $(v,a)\in\mathcal N$ and all $x\in\R^n$,
\begin{equation}\label{eq:log-estimate}
                \left|\log\frac{\psi_{v,a}(x)}{\psi_*(x)}\right|
                \le Cs\,(1+|x|).
\end{equation}
\end{lemma}

\begin{proof}
On a fixed ball the estimate follows from Lemma~\ref{lem:local} and the
positivity of $\psi_*$, after decreasing $s_0$. It remains to prove it on
$\Omega_R$ for one fixed $R\ge R_0$. For a one-sided comparison of
positive functions, a perturbation of size $O(s)$ of the potential and of
the eigenvalue is dominated by a constant shift of the energy, which
changes the exponential decay rate by $O(s)$ and accounts for the factor
$1+|x|$. We therefore construct comparison functions by shifting the
reference energy from $e_*$ to $e_*+\mu$ while keeping the boundary
values of $\psi_*$ fixed.

\smallskip\noindent\emph{Step 1. A family of exterior solutions.}
Choose $0<\mu_0<c_1$, with $c_1$ as in Lemma~\ref{lem:exterior}. For
$|\mu|\le\mu_0$ the exterior Dirichlet form of $-\Delta+V_*-e_*-\mu$ is
bounded below by $(c_1-\mu_0)\|w\|_2^2$ for all $w\in H^1_0(\Omega_R)$.
Since the potential is bounded,
this also controls $\|\nabla w\|_2^2$, so the form is coercive on
$H^1_0(\Omega_R)$. By the Lax--Milgram theorem there is a unique
$\Phi_\mu\in H^1(\Omega_R)$ solving
\begin{equation}\label{eq:exterior-dirichlet}
 (-\Delta+V_*-e_*-\mu)\Phi_\mu=0 \quad\text{in }\Omega_R,\qquad
 \Phi_\mu=\psi_* \quad\text{on }\partial\Omega_R .
\end{equation}
Indeed, $\Phi_\mu-\psi_*\in H^1_0(\Omega_R)$ solves the same equation
with right-hand side $\mu\psi_*$. At $\mu=0$ the right-hand side
vanishes, so $\Phi_0=\psi_*$. Lemma~\ref{lem:comparison} shows that
$\Phi_\mu\ge0$ and that $\Phi_\mu$ is nondecreasing in $\mu$. Since
$\Phi_\mu=\psi_*>0$ on $\partial\Omega_R$, the Harnack inequality
\cite[Theorem~8.20]{GT} gives $\Phi_\mu>0$ in $\Omega_R$.

\smallskip\noindent\emph{Step 2. Logarithmic convexity in the energy
shift.}
For $\mu_1,\mu_2\in[-\mu_0,\mu_0]$ and $0\le\alpha\le1$, set
$\mu^{(\alpha)}=(1-\alpha)\mu_1+\alpha\mu_2$. The geometric interpolant
$\Phi^{(\alpha)}=\Phi_{\mu_1}^{1-\alpha}\Phi_{\mu_2}^{\alpha}$ equals
$\psi_*$ on $\partial\Omega_R$, and a direct computation in $\Omega_R$
gives
\begin{equation}\label{eq:interpolant}
 (-\Delta+V_*-e_*-\mu^{(\alpha)})\,\Phi^{(\alpha)}
 =\alpha(1-\alpha)\,\Phi^{(\alpha)}\,
   \bigl|\nabla\log(\Phi_{\mu_1}/\Phi_{\mu_2})\bigr|^2\ge0 .
\end{equation}
The interpolant belongs to $H^1(\Omega_R)$ by the arithmetic--geometric
mean inequality and because the logarithmic gradients
$\nabla\log\Phi_\mu$ are bounded. Away from the boundary $\partial\Omega_R$,
this follows from the Harnack inequality on unit balls
\cite[Theorem~8.20]{GT} and interior gradient estimates. Near
$\partial\Omega_R$, boundary regularity and the positivity of $\psi_*$
give the bound. Lemma~\ref{lem:comparison}
therefore gives $\Phi_{\mu^{(\alpha)}}\le\Phi^{(\alpha)}$, which proves
that $\mu\mapsto\log\Phi_\mu(x)$ is convex for each $x\in\Omega_R$.

\smallskip\noindent\emph{Step 3. Size of the comparison functions.}
Local elliptic estimates bound $\Phi_{\mu_0}$ uniformly on $\Omega_R$,
and a chain of Harnack balls gives $\psi_*(x)\ge c e^{-C|x|}$. Hence
$\log(\Phi_{\mu_0}/\psi_*)\le C(1+|x|)$. Since $\log\Phi_\mu$ is convex
and nondecreasing in $\mu$ and $\Phi_0=\psi_*$, we obtain
$|\log(\Phi_{\pm \mu}/\psi_*)|\le(\mu/\mu_0)\log(\Phi_{\mu_0}/\psi_*)
\le C\mu(1+|x|)$ for $0\le\mu\le\mu_0$.

\smallskip\noindent\emph{Step 4. Comparison with the perturbed orbital.}
By \eqref{eq:scalar-equation} there is a constant $C_1$ with
$\|V-V_*\|_\infty+|e-e_*|\le C_1s$, and we may assume $C_1s_0\le\mu_0$.
Since $\psi_{v,a}>0$,
\[
 (-\Delta+V_*-e_*-C_1s)\,\psi_{v,a}\le0\le(-\Delta+V_*-e_*+C_1s)\,\psi_{v,a}
 \qquad\text{in }\Omega_R .
\]
On the sphere $\partial\Omega_R$, Lemma~\ref{lem:local} and the
positivity of $\psi_*$ give
$(1-C_2s)\psi_*\le\psi_{v,a}\le(1+C_2s)\psi_*$, where we may also assume
$C_2s_0\le1/2$. Lemma~\ref{lem:comparison}
therefore yields
$(1-C_2s)\,\Phi_{-C_1s}\le\psi_{v,a}\le(1+C_2s)\,\Phi_{C_1s}$ in
$\Omega_R$, and Step~3 gives \eqref{eq:log-estimate} there.
\end{proof}

\subsection{The zero-coupling map near the reference pair}

\begin{proof}[Proof of Proposition~\ref{prop:linear}]
Write $\tilde q_{v,a}=\gt_{v,a}/f_{v,a}=q_{v,a}/r$ and $\tilde q=q/r$.
These are positive continuous functions on $\Pi$, including the axis.
Since $r/p=\sqrt{1+r^2}$, the formula \eqref{eq:T0} becomes
\begin{equation}\label{eq:T0-lifted}
 \frac{T_0(v,a)}{p}
   =\sqrt{1+r^2}\;\frac{\tilde q_{v,a}^{\,2}}{1+r^2\tilde q_{v,a}^{\,2}} ,
\end{equation}
which exhibits $T_0(v,a)/p$ as a smooth function of the two positive
orbital amplitudes $f_{v,a}$ and $\gt_{v,a}$, also at the axis.

\smallskip\noindent\emph{The tail.}
Both orbital amplitudes are functions on $\Pi$, and $|x|=\sqrt{r^2+z^2}$
in both $\R^3$ and $\R^5$. Applying Lemma~\ref{lem:log} to each orbital
gives $\bigl|\log(\tilde q_{v,a}/\tilde q)\bigr|\le Cs(1+|x|)$ on $\Pi$.
By \eqref{eq:reference-decay} and $p/r\le1$, we also have
$\sqrt{1+r^2}\,\tilde q^{\,2}=(q/p)^2(p/r)\le Ce^{-2c|x|}$.

For fixed $r$, set $\mathcal Q_r(\tau)=\tau/(1+r^2\tau)$. Since
$0<\mathcal Q_r'(\tau)\le1$ for $\tau\ge0$, $\mathcal Q_r$ is $1$-Lipschitz. Using
\eqref{eq:T0-lifted} and then the logarithmic estimate, we obtain
\begin{align*}
 \frac{|T_0(v,a)-a_*|}{p}
 &=\sqrt{1+r^2}\,
   \bigl|\mathcal Q_r(\tilde q_{v,a}^{\,2})-\mathcal Q_r(\tilde q^{\,2})\bigr|\\
 &\le\sqrt{1+r^2}\,\bigl|\tilde q_{v,a}^{\,2}-\tilde q^{\,2}\bigr|\\
 &\le\sqrt{1+r^2}\,\tilde q^{\,2}\bigl(e^{2Cs(1+|x|)}-1\bigr).
\end{align*}
Applying $e^\tau-1\le\tau e^\tau$ with $\tau=2Cs(1+|x|)$ and decreasing
$s_0$ so that $2Cs_0\le c$, we deduce from the reference decay that
\begin{equation}\label{eq:T0-tail}
       \frac{|T_0(v,a)-a_*|}{p}
       \le Cs\,(1+|x|)\,e^{-c'|x|} .
\end{equation}
By \eqref{eq:T0-lifted}, $T_0(v,a)/p$ is continuous on $\Pi$, and by
\eqref{eq:T0-tail} and the decay of $a_*/p$, it vanishes at infinity.
Hence $T_0(v,a)\in\cA$.

\smallskip\noindent\emph{\ref{part:linear-derivative} Compact Fr\'echet
derivative.}
Let $\dot f$ and $\dot{\gt}$ be the derivatives of the two orbital amplitudes in
the direction $(w,\beta)$ given by Lemma~\ref{lem:local}. Differentiating
\eqref{eq:T0} formally, with $ra_*=q^2/(1+q^2)$, leads to the candidate
\begin{equation}\label{eq:DT0}
  \mathcal D[w,\beta]=2a_*\,(1-ra_*)
      \Bigl(\frac{\dot{\gt}}{\gt}-\frac{\dot f}{f}\Bigr) ,
\end{equation}
where $\dot g=r\,\dot{\gt}$ is the derivative of $g_{v,a}$, so that
$\dot{\gt}/\gt=\dot g/g$ for $r>0$. On each ball $f_{v,a}$
and $\gt_{v,a}$ are bounded above and below by positive constants,
uniformly in $(v,a)\in\mathcal N$, by \eqref{eq:log-estimate}. A
second-order Taylor expansion of \eqref{eq:T0-lifted} in these two
variables, together with \eqref{eq:local-remainder} and
\eqref{eq:local-linearized}, gives
\begin{equation}\label{eq:T0-local}
 \sup_{|x|\le L}
 \frac{\bigl|T_0(v,a)-a_*-\mathcal D[v-v_*,a-a_*]\bigr|}{p}
 \le C_{L} s^2 .
\end{equation}
Fix a direction $(w,\beta)$ with $\|w\|_\infty+\|\beta\|_{\cA}=1$. Along
$(v,a)=(v_*+\epsilon w,a_*+\epsilon\beta)$ we have $s=|\epsilon|$.
Dividing \eqref{eq:T0-tail} by $\epsilon$ and letting $\epsilon\to0$ at
fixed $x$ gives the same bound for the derivative,
$|\mathcal D[w,\beta]|/p\le C(1+|x|)e^{-c'|x|}$, uniformly over all such
directions. Combining \eqref{eq:T0-local} on $|x|\le L$ with these
two tail bounds on $|x|>L$ yields
\[
 \bigl\|T_0(v,a)-a_*-\mathcal D[v-v_*,a-a_*]\bigr\|_{\cA}
 \le C_{L} s^2+2Cs\,(1+L)\,e^{-c'L}
\]
for every sufficiently large $L$. Dividing by $s$ and letting first $s\to0$ and then
$L\to\infty$ proves Fr\'echet differentiability in $\cA$, with
$DT_0(v_*,a_*)=\mathcal D$. For unit directions, the functions
$\mathcal D[w,\beta]/p$ are bounded in $C^1$ on each compact subset of
$\Pi$ by \eqref{eq:local-linearized}, and they are uniformly small at
infinity. The Arzel\`a--Ascoli criterion stated after
Proposition~\ref{prop:compact} therefore gives compactness of
$\mathcal D$.

\smallskip\noindent\emph{\ref{part:linear-decay} Uniform decay of
$g_{v,a}$.}
In the lifted sector, $\psi_{v,a}/\psi_* = g_{v,a}/g$ for $r>0$. The
logarithmic estimate \eqref{eq:log-estimate} therefore gives
$g_{v,a}(x)\le g(x)e^{Cs(1+|x|)}$. Since $g=fq$ and $p\le1$,
\eqref{eq:reference-decay} gives $g(x)\le C_ge^{-c_g|x|}$ for some
$C_g,c_g>0$. Decreasing $s_0$ so that $Cs_0\le c_g/2$ leaves a uniform
exponential bound on $g_{v,a}$.
\end{proof}
\section{The interacting ground state far from the origin}\label{sec:current}

In this section we prove Proposition~\ref{prop:compact}. Throughout,
$(v,a)\in\mathcal N$ and $0\le\lambda\le\lambda_0$ are arbitrary, and all
constants are independent of them. We abbreviate $h=h_{v,a}$ and write
$\Psi$ for the ground state \eqref{eq:phase} of $H_\lambda(v,a\et)$ and
$E$ for its energy. With $W_x(y)=|x-y|^{-1}$, the eigenvalue equation
reads
\begin{equation}\label{eq:eigen}
  \bigl(h_x+h_y+\lambda W_x-E\bigr)\Psi=0 .
\end{equation}

\subsection{The ionic projection}\label{sec:channels}

\begin{figure}[htbp]
\centering
\begin{tikzpicture}[font=\small]
  \node[anchor=west,inner sep=0pt] at (0,2.4) {Energy of the residual ion in $y$};
  \draw[-{Stealth[length=2mm]}] (0,-0.28) -- (0,2.16);
  \node[left] at (0,0) {$e_1$};
  \node[left] at (0,1.3) {$e_2$};
  \draw[semithick] (-0.08,0) -- (2.65,0);
  \shade[bottom color=black!18,top color=white] (0,1.3) rectangle (2.65,2.03);
  \draw[semithick] (-0.08,1.3) -- (2.65,1.3);
  \draw[{Stealth[length=1.5mm]}-{Stealth[length=1.5mm]}]
    (0.32,0.04) -- (0.32,1.26) node[midway,right] {$\dion=e_2-e_1$};
  \node[anchor=west,align=left] at (2.85,1.62)
    {Ionic states orthogonal to $G(y)$\\Remainder $u(x,\cdot)$};
  \node[anchor=west,align=left] at (2.85,0)
    {Ionic ground state $G(y)$, $m_y=-1$\\Leading component $\phi(x)G(y)$, $m_x=0$};
\end{tikzpicture}
\caption{The ionic gap in the decomposition \eqref{eq:decomposition}.
Here $m_x$ and $m_y$ are the azimuthal quantum numbers in the two electron
coordinates. Since $m_x+m_y=-1$, the component with the ion in $G$ has
$m_x=0$ and carries no azimuthal paramagnetic current. The gap $\dion$
suppresses the remainder $u(x,\cdot)$ relative to $\phi(x)$ as
$|x|\to\infty$.}
\label{fig:ionic-gap}
\end{figure}
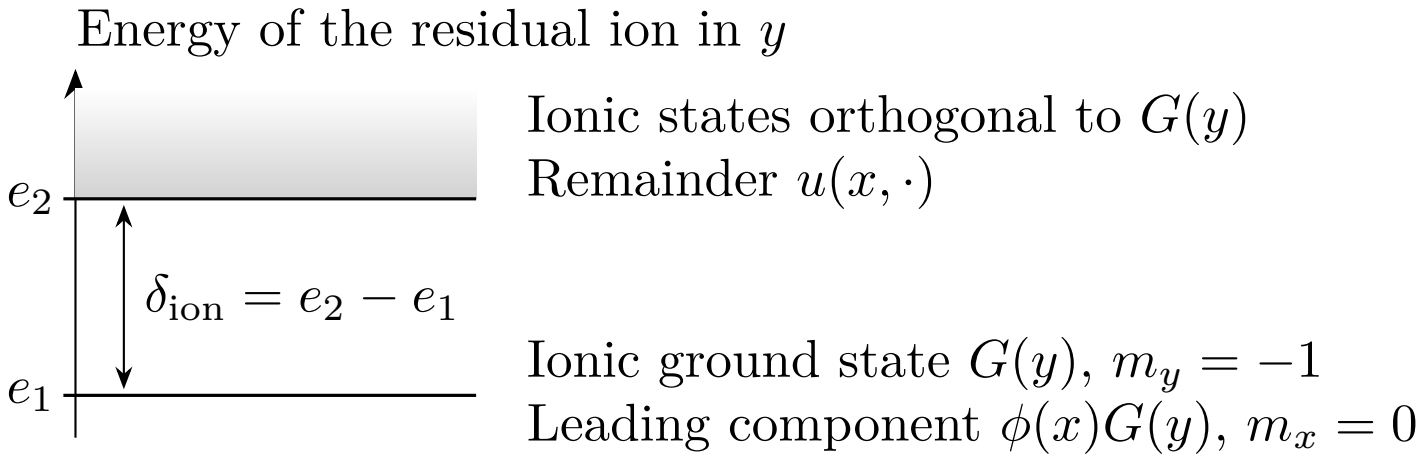

Recall from Section~\ref{sec:strategy} that the residual ion is the
one-electron system with Hamiltonian $h$. By
Lemma~\ref{lem:stability}\ref{part:stab-one} its two lowest levels
$e_1<e_2$ are simple. Throughout this section we write
$G=G_{v,a}=g_{v,a}e^{-i\theta}$ for its ground-state orbital and
$\dion=e_2-e_1$ for the ionic gap. Since $e_1\to e_g$ and $e_2\to0$ as
$s\to0$, we may assume $|e_g|/2\le\dion\le2|e_g|$. For fixed $x$, we
project $\Psi(x,\cdot)$ onto $G$ in the $y$ variable (see \cite{KD} for
the corresponding large-distance analysis in atoms and molecules),
\begin{equation}\label{eq:decomposition}
 \phi(x)=\langle G,\Psi(x,\cdot)\rangle_y,\qquad
 u(x,\cdot)=\Psi(x,\cdot)-\phi(x)G .
\end{equation}
Thus $u(x,\cdot)=Q\Psi(x,\cdot)$ with the orthogonal projector
$Q=I-|G\rangle\langle G|$ onto $\{G\}^\perp$ in $L^2(\R^3_y)$. We write
$U_\perp(x)=\|u(x,\cdot)\|_{L^2_y}$ for the norm of the remainder at
fixed $x$.
Figure~\ref{fig:ionic-gap} shows how the ionic gap separates the two
components.

\begin{lemma}[The two components]\label{lem:components}
\leavevmode
\begin{enumerate}[label=\textup{(\roman*)},leftmargin=*]
\item\label{part:comp-regularity}
$\phi\in H^2(\R^3)$, $u\in H^2(\R^6)$ and $U_\perp\in H^1(\R^3)$, and
$\phi$ and $U_\perp$ are bounded and continuous.
\item\label{part:comp-symmetry}
$\phi$ is real and axisymmetric, $(L_{z,x}+L_{z,y})u=-u$, and
$\rho=2(\phi^2+U_\perp^2)$.
\item\label{part:comp-reference}
At $(v_*,a_*)$ and $\lambda=0$ we have $\phi=f/\sqrt2$ and
$U_\perp=g/\sqrt2$. In general,
$\sup_{x}\bigl(|\phi-f/\sqrt2|+|U_\perp-g/\sqrt2|\bigr)$ tends to zero as
$s$ and $\lambda$ tend to zero.
\end{enumerate}
\end{lemma}

\begin{proof}
\ref{part:comp-regularity} The Sobolev regularity follows from
$\Psi\in H^2(\R^6)$, $G\in H^2(\R^3)$ and
$|\nabla U_\perp|\le\|\nabla_xu\|_{L^2_y}$. By the Sobolev embedding in
the three variables $x$, every $\Phi\in H^2(\R^6)$ defines a bounded
continuous map $x\mapsto\Phi(x,\cdot)$ into $L^2(\R^3_y)$, with
\begin{equation}\label{eq:embedding}
  \sup_{x\in\R^3}\|\Phi(x,\cdot)\|_{L^2_y}\le C\|\Phi\|_{H^2(\R^6)} .
\end{equation}

\ref{part:comp-symmetry} By \eqref{eq:symmetries} and $L_zG=-G$,
$L_z\phi=\langle G,L_{z,x}\Psi\rangle_y
   =-\phi-\langle L_zG,\Psi\rangle_y=0$,
so $\phi$ is independent of the azimuthal angle of $x$. Since
$G(\sigma y)=\overline{G(y)}$ and $\mathcal S\Psi=\Psi$, changing $y$ to
$\sigma y$ in \eqref{eq:decomposition} gives
$\phi(\sigma x)=\overline{\phi(x)}$. As $\phi(\sigma x)=\phi(x)$, $\phi$
is real. Both $\Psi$ and
$\phi\otimes G$ are eigenfunctions of $L_{z,x}+L_{z,y}$ with eigenvalue
$-1$, hence so is $u$. The cross term vanishes when we expand
$\rho(x)=2\|\phi(x)G+u(x,\cdot)\|_{L^2_y}^2$.

\ref{part:comp-reference} Substituting \eqref{eq:reference-determinant}
into \eqref{eq:decomposition} gives $\phi=f/\sqrt2$ and
$u=-G\otimes f/\sqrt2$. The convergence follows from
\eqref{eq:embedding}, since $\Psi\to\Psi_*$ in $H^2(\R^6)$ and
$G_{v,a}\to G_{v_*,a_*}$ in $L^2(\R^3)$ by Lemma~\ref{lem:stability}.
\end{proof}

At the reference pair the ratio of the two components is
$U_\perp/\phi=g/f=q$, which decays exponentially by
\eqref{eq:reference-decay}. For $\lambda>0$ the Coulomb repulsion couples
them. The distant electron produces the potential $W_x$ at the position
of the ion. Its mean and its standard deviation in the state $G$ are
\begin{equation}\label{eq:coulomb-moments}
  W_G(x)=\langle G,W_xG\rangle_y,
  \qquad
  C_x=\bigl\|\Wt_xG\bigr\|_{L^2_y},
\end{equation}
where $\Wt_x=W_x-W_G(x)$ is the fluctuation of the potential about its
mean. Multiplying $G$ by the constant $W_G(x)$ leaves the ion in the same
orbital. Only the fluctuation couples $G$ to excited ionic states, and
$Q W_xG=\Wt_xG$. By
Proposition~\ref{prop:linear}\ref{part:linear-decay},
$|G(y)|\le Ce^{-c|y|}$ uniformly in $(v,a)$, and this gives
\begin{equation}\label{eq:coulomb-bounds}
   0\le W_G(x)\le C,\qquad C_x\le\frac{C}{(1+|x|)^{2}}\qquad(x\in\R^3) .
\end{equation}
On bounded sets this follows by integrating $|x-y|^{-1}$ and
$|x-y|^{-2}$ near $x$. For $|x|>1$, the mean minimizes the mean square
deviation, so $C_x\le\|(W_x-|x|^{-1})G\|_{L^2_y}$. For $|y|\le|x|/2$ we
use $|W_x(y)-|x|^{-1}|\le2|y|/|x|^2$, and for larger $|y|$ the
exponential bound on $G$ and the local integrability of $|x-y|^{-2}$.

\begin{lemma}[Equations for the two components]\label{lem:channel}
Set $L=-\Delta_x+v+e_1-E$. Then
\begin{align}
 (L+a^2+\lambda W_G)\,\phi&=-\lambda\,\langle\Wt_xG,u\rangle_y,
       \label{eq:channel}\\
 (h_x+h_y-E+\lambda QW_x)\,u&=-\lambda\,\phi\,\Wt_xG ,
       \label{eq:resid}
\end{align}
where $|\langle\Wt_xG,u\rangle_y|\le C_x U_\perp$. Moreover, in the sense
of distributions on $\R^3$,
\begin{equation}\label{eq:norm-channel}
                 (L+\dion)\,U_\perp\le\lambda\, C_x|\phi| .
\end{equation}
\end{lemma}

\begin{proof}
Take the inner product of \eqref{eq:eigen} with $G$ in the $y$ variable.
Since $\phi$ is independent of the azimuthal angle $\theta_x$, the
first-order magnetic term $-2i(a/r)\partial_{\theta_x}\phi$
vanishes. Hence
\[
  \langle G,h_x\Psi\rangle_y=h_x\phi=(-\Delta_x+a^2+v)\phi.
\]
Moreover,
$\langle G,h_y\Psi\rangle_y=e_1\phi$, and
$\langle G,W_x\Psi\rangle_y=W_G\phi+\langle\Wt_xG,u\rangle_y$ because
$u(x,\cdot)$ is orthogonal to $G$. This gives \eqref{eq:channel}. Next
apply $Q$ to \eqref{eq:eigen}. The projector $Q$ commutes with $h_x+h_y$,
since it acts only in $y$ and $G$ is an eigenfunction of $h_y$. With
$QW_x\Psi=QW_xu+\phi\,\Wt_xG$ this gives \eqref{eq:resid}.

For \eqref{eq:norm-channel} we use Kato's inequality for functions with
values in the Hilbert space $L^2(\R^3_y)$ \cite{HSU}, which we derive
directly. Write $\nabla_{\!\A}=\nabla_x+ia\et$, so that
$(-i\nabla_x+a\et)^2=-\nabla_{\!\A}^2$, and
$U_\epsilon=(U_\perp^2+\epsilon^2)^{1/2}$ for $\epsilon>0$. Since
$\re\langle u,ia\et\,u\rangle_y=0$, we have
$U_\epsilon\nabla U_\epsilon=\re\langle u,\nabla_{\!\A}u\rangle_y$ and
hence $|\nabla U_\epsilon|\le\|\nabla_{\!\A}u\|_{L^2_y}$. Taking the
divergence gives
$U_\epsilon\Delta U_\epsilon+|\nabla U_\epsilon|^2
  =\|\nabla_{\!\A}u\|_{L^2_y}^2+\re\langle u,\nabla_{\!\A}^2u\rangle_y$,
so that
$-U_\epsilon\Delta U_\epsilon
  \le\re\langle u,(-i\nabla_x+a\et)^2u\rangle_y$.
We now insert \eqref{eq:resid}. On $\{G\}^\perp$ we have $h_y\ge e_2$, and
$\langle u,QW_xu\rangle_y=\langle u,W_xu\rangle_y\ge0$. The right-hand
side is therefore at most
$-(v+e_2-E)U_\perp^2+\lambda C_x|\phi|U_\perp$. Dividing by $U_\epsilon$
and letting $\epsilon\downarrow0$ gives \eqref{eq:norm-channel}, because
$L+\dion=-\Delta_x+v+e_2-E$.
\end{proof}

\subsection{Positivity of \texorpdfstring{$\phi$}{phi} and relative decay of the remainder}
\label{sec:tail}

Equations \eqref{eq:channel} and \eqref{eq:norm-channel} suggest that
$U_\perp$ decays faster than $\phi$ far from the origin. In
\eqref{eq:norm-channel}, the ionic gap $\dion$ is bounded below by a
positive constant, while the coupling coefficient $\lambda C_x$ decays
as $O(|x|^{-2})$. To prove this relative decay, we compare the two
components on the exterior domain $\Omega_R$. Although $L$ need not be
nonnegative on $\R^3$, its Dirichlet form on $\Omega_R$ has a positive
lower bound for sufficiently large $R$, so the comparison principle of
Lemma~\ref{lem:comparison} applies.

\begin{lemma}[Positivity and relative tail]\label{lem:tail}
After decreasing $s_0$ and $\lambda_0$, there are constants $R_1$ and $C$
such that the following holds.
\begin{enumerate}[label=\textup{(\roman*)},leftmargin=*]
\item\label{part:tail-positive}
$\phi>0$ on $\R^3$, and $\phi$ is bounded below on every bounded subset
of $\R^3$ by a positive constant that does not depend on $(v,a)$ and
$\lambda$. In particular $\rho>0$ everywhere.
\item\label{part:tail-harnack}
$|\nabla\phi(x)|\le C\phi(x)$ and $\sup_{B_4(x)}\phi\le C\phi(x)$ for
$|x|\ge R_1$.
\item\label{part:tail-decay}
The remainder decays relative to the leading component,
\begin{equation}\label{eq:relative-tail}
              \frac{U_\perp(x)}{\phi(x)}\le \frac{R_1^2}{|x|^2}
                       \qquad (|x|\ge R_1).
\end{equation}
\end{enumerate}
\end{lemma}

\begin{proof}
\emph{Step 1. Choice of constants.}
At the reference pair and $\lambda=0$ we have $e_1=E=e_g$, so
$L=-\Delta+v_*$, which differs from the operator $-\Delta+v_*+a_*^2$ of
the sector $m=0$ by $a_*^2$. Since $a_*$ and $q$ tend to zero at infinity,
we can fix $R\ge R_0$, depending only on the reference pair, such that
$q\le1/4$ and $a_*^2\le\min\{|e_g|/64,\,c_1/2\}$ on $\{|x|\ge R\}$. By
Lemma~\ref{lem:exterior} for the sector $m=0$, the exterior Dirichlet
form of $-\Delta+v_*$ on $H^1_0(\Omega_R)$ is then bounded below by
$c_1/2$, and we set $c_2=c_1/4$. Since
$\|v-v_*\|_\infty+|e_1-e_g|+|E-e_g|\le C(s+\lambda)$ by
Lemma~\ref{lem:stability}, we can decrease $s_0$ and $\lambda_0$ so that,
for all parameters, the exterior Dirichlet form of $L$ on
$H^1_0(\Omega_R)$ is bounded below by $c_2$ and, by
\eqref{eq:coulomb-bounds},
\begin{equation}\label{eq:small-coefficients}
  a^2+\lambda W_G\le\tfrac14\dion\quad\text{and}\quad
  \lambda C_x\le\tfrac14\dion\quad\text{on }\Omega_R,\qquad
  2\dion\,\lambda\,\overline C<c_2^2 ,
\end{equation}
where $\overline C=\sup_xC_x$.
By Lemma~\ref{lem:components}\ref{part:comp-reference} and $q\le1/4$ on
$\partial B_R$, we can also arrange that
\begin{equation}\label{eq:interior}
  \phi\ge c_3>0\quad\text{on }\overline{B_{R+1}},\qquad
  U_\perp\le\phi\quad\text{on }\partial B_R ,
\end{equation}
where $c_3$ is half the minimum of $f/\sqrt2$ on $\overline{B_{R+1}}$.

\smallskip\noindent\emph{Step 2. The ordering $U_\perp\le\phi$ in the
exterior.}
Put $D=\phi-U_\perp$. Writing $U_\perp=\phi-D$ in the bound
$-\lambda\langle\Wt_xG,u\rangle_y\ge-\lambda C_xU_\perp$ and subtracting
\eqref{eq:norm-channel} from \eqref{eq:channel}, we obtain in $\Omega_R$
\begin{align*}
 (L+\dion-\lambda C_x)\,D
 &\ge(\dion-a^2-\lambda W_G-\lambda C_x)\,\phi-\lambda C_x|\phi|\\
 &\ge-2\dion\,\phi_-,\\
 (L+a^2+\lambda W_G+\lambda C_x)\,\phi&\ge\lambda C_xD
    \ge-\lambda\,\overline C\,D_- .
\end{align*}
The second inequality holds because, by
\eqref{eq:small-coefficients}, the coefficient of $\phi$ lies between
$\dion/2$ and $\dion$. Both operators on the left have exterior Dirichlet
form bounded below by $c_2$, and $D$ and $\phi$ are nonnegative on
$\partial B_R$ by \eqref{eq:interior}. Lemma~\ref{lem:comparison}
therefore gives
\[
 c_2\|D_-\|_{L^2(\Omega_R)}\le2\dion\|\phi_-\|_{L^2(\Omega_R)},\qquad
 c_2\|\phi_-\|_{L^2(\Omega_R)}
     \le\lambda\,\overline C\,\|D_-\|_{L^2(\Omega_R)}.
\]
By the last condition in \eqref{eq:small-coefficients}, both negative
parts $\phi_-$ and $D_-$ vanish. Thus $0\le U_\perp\le\phi$ in $\Omega_R$.

\smallskip\noindent\emph{Step 3. A scalar equation for $\phi$.}
Define $\varkappa=\langle\Wt_xG,u\rangle_y/\phi$ where $\phi\ne0$ and
$\varkappa=0$ elsewhere. By Step~2 and \eqref{eq:interior}, $\varkappa$
is bounded, with $|\varkappa|\le C_x$ in $\Omega_R$. Hence
\eqref{eq:channel} becomes the scalar equation
$(L+a^2+\lambda W_G+\lambda\varkappa)\phi=0$ on $\R^3$ with a uniformly
bounded potential, and $\phi\ge0$. The Harnack inequality
\cite[Theorem~8.20]{GT} and \eqref{eq:interior} give $\phi>0$ everywhere,
with a uniform positive lower bound on every ball. Since
$\rho\ge2\phi^2$, this proves \ref{part:tail-positive}. The Harnack
inequality and interior gradient estimates give \ref{part:tail-harnack}
for any $R_1\ge R+5$.

\smallskip\noindent\emph{Step 4. Comparison with $R_1^2|x|^{-2}\phi$.}
Take $\eta(x)=R_1^2/|x|^2$, so that $|\nabla\eta|=2\eta/|x|$ and
$\Delta\eta=2\eta/|x|^2$. By Step~3, \eqref{eq:small-coefficients} and
\ref{part:tail-harnack}, we have in $\Omega_{R_1}$
\begin{align*}
 (L+\dion)(\eta\phi)
 &=\eta\,(\dion-a^2-\lambda W_G-\lambda\varkappa)\,\phi
    -2\nabla\eta\cdot\nabla\phi-\phi\,\Delta\eta\\
 &\ge\eta\,\Bigl(\tfrac12\dion-\frac{4C}{|x|}-\frac{2}{|x|^2}\Bigr)\phi
  \ \ge\ \lambda C_x\,\phi
\end{align*}
for $R_1$ sufficiently large, since the derivative errors divided by
$\eta$ are $O(R_1^{-1})$ and $\lambda C_x/\eta\le C/R_1^2$. Subtracting
\eqref{eq:norm-channel} gives $(L+\dion)(\eta\phi-U_\perp)\ge0$ in
$\Omega_{R_1}$, and $\eta\phi-U_\perp=\phi-U_\perp\ge0$ on
$\partial B_{R_1}$. Lemma~\ref{lem:comparison} yields
$U_\perp\le\eta\phi$ in $\Omega_{R_1}$, which is
\eqref{eq:relative-tail}.
\end{proof}

\subsection{A local estimate for the gradient}\label{sec:gradient}

Lemma~\ref{lem:tail} controls only the $L^2_y$ norm of $u(x,\cdot)$,
whereas the current involves $\nabla_xu$. We bound it by a local elliptic
estimate for \eqref{eq:resid}.

\begin{lemma}[Local regularity in the first electron coordinate]
\label{lem:grad}
There is a constant $C$ such that, for every $x_0\in\R^3$ and with
$B_j=B_j(x_0)$,
\begin{multline}\label{eq:grad}
 \sup_{x\in B_1}\|\nabla_xu(x,\cdot)\|_{L^2_y}
 +\sup_{\substack{x,x'\in B_1\\ x\ne x'}}
   \frac{\|\nabla_xu(x,\cdot)-\nabla_xu(x',\cdot)\|_{L^2_y}}{|x-x'|^{1/2}}\\
 \le C\Bigl(\|U_\perp\|_{L^2(B_4)}
        +\lambda\sup_{x\in B_4}C_x|\phi(x)|\Bigr).
\end{multline}
The same estimate holds with $u$ replaced by $\Psi$ and the right-hand
side replaced by $C\|\Psi\|_{L^2(B_4\times\R^3)}\le C$. In particular
$x\mapsto\Psi(x,\cdot)$ is continuously differentiable from $\R^3$ into
$L^2(\R^3_y)$, and $\rho$ and $\jp$ are continuous.
\end{lemma}

\begin{proof}
Denote the right-hand side of \eqref{eq:resid} by $\Xi$ and the quantity
in parentheses in \eqref{eq:grad} by $M_0$. Since
$\|\Xi(x,\cdot)\|_{L^2_y}=\lambda C_x|\phi(x)|$, both $u$ and $\Xi$ are
bounded by $CM_0$ in $L^2(B_4\times\R^3)$. All cutoffs below are
functions of $x$.

Test \eqref{eq:resid} with $\chi^2u$ for a cutoff $\chi$ in $B_4$ equal
to one on $B_3$. The compressed Coulomb term stays nonnegative,
$\langle\chi^2u,QW_xu\rangle=\langle\chi u,W_x\chi u\rangle\ge0$, because
$Q$ commutes with the cutoff and $Qu=u$. Absorbing the cutoff cross term
gives an $H^1$ bound $CM_0$ on $B_3\times\R^3$. A second cutoff gives an
$H^2$ bound $CM_0$ on $B_2\times\R^3$, by the graph estimate for
$h_x+h_y+\lambda QW_x$. Indeed,
$\|QW_x\Phi\|_{L^2(\R^6)}\le2\|\nabla_y\Phi\|_{L^2(\R^6)}$ by
\eqref{eq:hardy}, and the bounded first-order terms and the cutoff
commutators require only first derivatives.

In three dimensions an $H^2$ bound in $x$ does not control the gradient
pointwise. For a cutoff $\chi_1$ in $B_2$ equal to one on $B_1$, we
therefore write $(-\Delta_x+h_y+m_0)(\chi_1u)=\Xi_1$ with a constant $m_0$
such that $h_y+m_0\ge1$, where $\Xi_1$ collects $\chi_1\Xi$, the Coulomb
term $-\lambda\chi_1QW_xu$, and terms involving $u$ or its first
$x$-derivatives, with bounded coefficients. The preceding estimate gives
$\|\Xi_1\|_{L^6(\R^3_x;L^2_y)}\le CM_0$, by the Sobolev embedding in $x$
applied to $u$, $\nabla_xu$ and $\nabla_yu$, and by Hardy's inequality in
$y$ at each fixed $x$ for $W_xu$. The operators $-\Delta_x$ and $h_y$
commute. By the spectral theorem for $h_y$, the inverse of
$-\Delta_x+h_y+m_0$ acts by convolution in $x$ with the operator-valued
Yukawa kernel $K(x)=e^{-|x|\sqrt{h_y+m_0}}/(4\pi|x|)$. For $k=1,2$,
each derivative of the kernel of order $k$ has operator norm at most
$C|x|^{-1-k}e^{-|x|/2}$. The first derivative thus belongs to
$L^{6/5}(\R^3)$. For a unit vector $\omega$ and $0<\delta\le1$, we estimate
$\nabla K(x+\delta\omega)-\nabla K(x)$ using the first derivative bound within
$2\delta$ of either singularity, $0$ or $-\delta\omega$. On the complement, the
second derivative bound gives $C\delta|x|^{-3}$ by the mean value
estimate. Each region contributes $O(\delta^{3/5})$ to the integral
of the $6/5$ power of the operator norm, so the $L^{6/5}$ norm is
$O(\delta^{1/2})$. H\"older's inequality with exponents $6/5$ and $6$
then gives \eqref{eq:grad}.
The same argument applies to $\Psi$ and \eqref{eq:eigen}, with the full
positive interaction and zero right-hand side.
\end{proof}

Far from the origin, the right-hand side of \eqref{eq:grad} is small
relative to $\phi$. Let $|x|\ge R_1+5$. For $x'\in B_4(x)$ we have
$U_\perp(x')\le C(1+|x|)^{-2}\phi(x')$ by \eqref{eq:relative-tail},
$C_{x'}\le C(1+|x|)^{-2}$ by \eqref{eq:coulomb-bounds}, and
$\phi(x')\le C\phi(x)$ by Lemma~\ref{lem:tail}\ref{part:tail-harnack}.
Hence \eqref{eq:grad} yields
\begin{equation}\label{eq:relative-gradient}
 \frac{\|\nabla_xu(x,\cdot)\|_{L^2_y}}{\phi(x)}
       \le \frac{C}{(1+|x|)^{2}}\qquad (|x|\ge R_1+5).
\end{equation}

\subsection{Decay, continuity and compactness}\label{sec:compactness}

\begin{proof}[Proof of Proposition~\ref{prop:compact}]
Part~\ref{part:compact-density} is contained in
Lemmas~\ref{lem:tail}\ref{part:tail-positive} and~\ref{lem:grad}.

\smallskip\noindent\emph{Step 1. Only the remainder carries azimuthal
current.}
Since $\et\cdot\nabla_x=ir^{-1}L_{z,x}$, \eqref{eq:data} gives
$j^{\rm p}_\theta=(2/r)\re\langle\Psi,L_{z,x}\Psi\rangle_y$ for $r>0$.
By Lemma~\ref{lem:components}\ref{part:comp-symmetry}, $L_{z,x}\phi=0$ and
$L_{z,x}u=-\Gamma u$, where $\Gamma=1+L_{z,y}$ is a self-adjoint operator
on $L^2(\R^3_y)$ with integer spectrum. Since $\Gamma G=0$, the function
$L_{z,x}u(x,\cdot)$ is orthogonal to $G$. Hence only the remainder
contributes,
\begin{equation}\label{eq:current-u}
 j^{\rm p}_\theta=\frac{2}{r}\,\langle u,L_{z,x}u\rangle_y
               =-\frac{2}{r}\,\langle u,\Gamma u\rangle_y .
\end{equation}
Every integer $m$ satisfies $|m|\le m^2$, so the spectral theorem for
$\Gamma$ gives
$|\langle u,\Gamma u\rangle_y|\le\|\Gamma u\|_{L^2_y}^2
 =\|L_{z,x}u\|_{L^2_y}^2$.
The Cauchy--Schwarz inequality gives a second bound for the same inner product,
\[
 |\langle u,\Gamma u\rangle_y|
 \le \|u\|_{L^2_y}\|\Gamma u\|_{L^2_y}
 = U_\perp\|L_{z,x}u\|_{L^2_y}.
\]
Using
$\|L_{z,x}u\|_{L^2_y}\le r\|\nabla_xu\|_{L^2_y}$ and $\rho\ge2\phi^2$, we
obtain
\begin{equation}\label{eq:angular-current}
 |T_\lambda(v,a)|\le\min\left\{
  \frac{U_\perp\|\nabla_xu\|_{L^2_y}}{\phi^2},\
  \frac{r\,\|\nabla_xu\|_{L^2_y}^2}{\phi^2}\right\}.
\end{equation}

\smallskip\noindent\emph{Step 2. The tail.}
Let $|x|\ge R_1+5$. For $r\ge1$, we use the first term in the minimum
in \eqref{eq:angular-current}. Its two factors, $U_\perp/\phi$ and
$\|\nabla_xu\|_{L^2_y}/\phi$, are each bounded by $C(1+|x|)^{-2}$ by
\eqref{eq:relative-tail} and \eqref{eq:relative-gradient}, respectively.
Since $1/p(r)\le\sqrt{2}$, this gives
$|T_\lambda(v,a)|/p(r)\le C(1+|x|)^{-4}$. For $0<r<1$, we use the
second term in the minimum. After division by $p(r)$, it becomes
$\bigl(r/p(r)\bigr)\bigl(\|\nabla_xu\|_{L^2_y}/\phi\bigr)^2$. Since
$r/p(r)=\sqrt{1+r^2}\le\sqrt{2}$, \eqref{eq:relative-gradient} gives
the same decay bound uniformly as $r\downarrow0$.

\smallskip\noindent\emph{Step 3. Regularity up to the axis.}
Let $\mathcal P_0$ be the spectral projection of $\Gamma$ for the
eigenvalue $0$, acting in the $y$ variable, and put
$\Psi'=(I-\mathcal P_0)\Psi$. Thus $\Psi'$ is $\Psi$ minus its component
with azimuthal quantum number $m_x=0$ in the coordinate $x$. Since
$\Gamma\mathcal P_0=0$, replacing $\Psi$ by $\Psi'$
leaves
$\langle\Psi,L_{z,x}\Psi\rangle_y=-\langle\Psi,\Gamma\Psi\rangle_y$
unchanged. The operator $\mathcal P_0$ commutes with derivatives in $x$,
so $\Psi'$ satisfies the same local bounds as $\Psi$ in
Lemma~\ref{lem:grad}. At a point $x$ on the axis $L_{z,x}\Psi$ vanishes,
so $\Gamma\Psi(x,\cdot)=0$ and $\Psi'(x,\cdot)=0$. By axial symmetry it suffices to consider points
$x=(r,0,z)$ in Cartesian coordinates. There
$r^{-1}\partial_\theta\Psi'=\partial_{x_2}\Psi'$ and
$\Psi'(r,0,z)=r\int_0^1\partial_{x_1}\Psi'(tr,0,z)\dd t$, so that
\begin{equation}\label{eq:axis}
 \frac{T_\lambda(v,a)}{p}
  =-\frac{2\sqrt{1+r^2}}{\rho(r,z)}\,
   \im\Bigl\langle\int_0^1\partial_{x_1}\Psi'(tr,0,z)\dd t,\,
        \partial_{x_2}\Psi'(r,0,z)\Bigr\rangle_y .
\end{equation}
By Lemma~\ref{lem:grad} the right-hand side is continuous for all
$r\ge0$. By the H\"older bound for $\Psi$ and the lower bound for $\rho$
on balls in Lemma~\ref{lem:tail}\ref{part:tail-positive}, the functions
$T_\lambda(v,a)/p$ are bounded and equicontinuous on each compact subset
of $\Pi$, uniformly in the parameters. Together with Step~2 this shows
that $T_\lambda(v,a)\in\cA$ and proves \eqref{eq:T-decay}.

\smallskip\noindent\emph{Step 4. Compactness and continuity.}
By Steps~2 and~3 and the Arzel\`a--Ascoli criterion, the functions
$T_\lambda(v,a)/p$ form a relatively compact subset of $C_0(\Pi)$. Now
let the parameters $(v_n,a_n,\lambda_n)$ converge to $(v,a,\lambda)$, with
ground states $\Psi_n$ and $\Psi$. By
Lemma~\ref{lem:stability}\ref{part:stab-state} and \eqref{eq:embedding},
$\Psi_n\to\Psi$ uniformly in $x$ with values in $L^2_y$. Their first $x$
derivatives converge uniformly as well, by difference quotients and the
common H\"older bound of Lemma~\ref{lem:grad}. By \eqref{eq:axis} and the
lower bound for the densities, $T_{\lambda_n}(v_n,a_n)/p$ converges to
$T_\lambda(v,a)/p$ uniformly on compact subsets of $\Pi$. The uniform
tail estimate of Step~2 gives convergence in $\cA$.
\end{proof}
\section{Scalar variations supply the missing directions}\label{sec:range}

In this section we prove Proposition~\ref{prop:range}. The coupling is
zero throughout and, unless stated otherwise, derivatives are taken at the
reference pair $(v_*,a_*)$. A duality
argument identifies the directions missing from the range of $L_*$ with
its kernel, and shows that a kernel direction which is orthogonal to all
scalar variations, in the inner product weighted by $\rho_*$, leaves the
density unchanged to first order. Such a
direction rotates the pair of orbital amplitudes $(f,g)$ pointwise by an
infinitesimal angle, which satisfies a transport equation along
$\nabla\log q$. The mass difference \eqref{eq:reference-mass} and the
flow of \eqref{eq:reference-ratio} then force this angle to vanish.

\subsection{Duality}\label{sec:duality}

For $(v,a)\in\mathcal N$ let $\mathcal E(v,a)=e_1+e_2$ be the ground-state
energy of $H_0(v,a\et)$, and let $\rho=f_{v,a}^2+g_{v,a}^2$ and
$j^{\rm p}_\theta=-g_{v,a}^2/r$ be the density and paramagnetic current of
its ground state, as in \eqref{eq:determinant-data}. By
Lemma~\ref{lem:stability}\ref{part:stab-one}, the energy is analytic in
$(v,a)$, and $\rho$ and $j^{\rm p}_\theta$ are differentiable with values
in $L^1(\R^3)$. For directions $w\in L^\infty_{\mathrm{ax}}$ and
$\beta\in\cA$, the Hellmann--Feynman theorem gives, at every $(v,a)$ in
the interior of $\mathcal N$,
\begin{equation}\label{eq:hellmann-feynman}
 D_v\mathcal E[w]=\int_{\R^3} w\,\rho\dd x,\qquad
 D_a\mathcal E[\beta]=2\int_{\R^3} \beta\,\rho\, J_0\dd x .
\end{equation}
The factor $2$ arises because the kinetic energy $(-i\nabla+\A)^2$ carries
no factor $1/2$. Here $\rho J_0=\rho a+j^{\rm p}_\theta$ is the azimuthal
component of the physical current at zero coupling, so zero current
means that the energy is stationary with respect to $a$. At
the reference pair $J_0(v_*,a_*)=0$, and the product rule gives
$D(\rho J_0)=\rho_*\,DJ_0$ there. On $\cA$ we use the inner product
$(\beta,\beta')_*=\int_{\R^3}\rho_*\,\beta\,\beta'\dd x$, which satisfies
$|(\beta,\beta')_*|\le2\|\beta\|_{\cA}\|\beta'\|_{\cA}$. Differentiating \eqref{eq:hellmann-feynman} once more at $(v_*,a_*)$ and
using the symmetry of the second derivative of $\mathcal E$, we obtain,
for $\beta,\beta'\in\cA$ and $w\in L^\infty_{\mathrm{ax}}$,
\begin{equation}\label{eq:hessian}
 (\beta,L_*\beta')_*=(L_*\beta,\beta')_*,\qquad
 2\,(\beta,D_vJ_0[w])_*=\int_{\R^3} w\, D_a\rho[\beta]\dd x .
\end{equation}

\begin{lemma}[Reduction to kernel directions]\label{lem:duality}
Suppose that the only $\beta\in\ker L_*$ with $D_a\rho[\beta]=0$ is
$\beta=0$. Then the conclusion of Proposition~\ref{prop:range} holds.
\end{lemma}

\begin{proof}
The range $L_*\cA$ is closed and its codimension equals
$N=\dim\ker L_*$. By the first identity in \eqref{eq:hessian}, each
$\beta\in\ker L_*$ gives a continuous functional $(\beta,\cdot)_*$ on
$\cA$ that annihilates $L_*\cA$. Positive definiteness makes these
functionals independent for independent $\beta$. Since the annihilator of
$L_*\cA$ has dimension $N$, they exhaust it. Suppose now that the
subspace $L_*\cA+D_vJ_0[C^\infty_{c,\mathrm{ax}}]$ is not all of $\cA$.
It is closed, because it contains the closed subspace $L_*\cA$ of finite
codimension. By the Hahn--Banach theorem a nonzero continuous functional
annihilates it. This functional is $(\beta,\cdot)_*$ for some nonzero
$\beta\in\ker L_*$, and it annihilates every scalar variation
$D_vJ_0[w]$. By the second identity in \eqref{eq:hessian},
$\int_{\R^3}w\,D_a\rho[\beta]\dd x=0$ for all
$w\in C^\infty_{c,\mathrm{ax}}$. Since the density derivative
$D_a\rho[\beta]\in L^1(\R^3)$ is axisymmetric, it vanishes. This
contradicts the hypothesis.
\end{proof}

\subsection{An infinitesimal rotation of the orbital pair}
\label{sec:transport}

Fix $\beta\in\ker L_*$ with $D_a\rho[\beta]=0$. We write dots for
derivatives at the reference pair as the azimuthal component $a$ varies
in the direction $\beta$, with $v_*$ fixed. Thus $\dot f$ and $\dot g$ are the
derivatives of the real orbital amplitudes $f_{v,a}$ and $g_{v,a}$, and
$\dot e_f$ and $\dot e_g$ those of their eigenvalues $e_2$ and $e_1$. By
Lemma~\ref{lem:local}, $\dot f$ and $\dot g/r$ are continuously
differentiable on $\Pi$, up to the axis.

Since $\rho=f_{v,a}^2+g_{v,a}^2$, the hypothesis $D_a\rho[\beta]=0$ reads
$f\dot f+g\dot g=0$. Hence
\begin{equation}\label{eq:rotation}
  \dot f=-\vartheta\, g,\qquad \dot g=\vartheta\, f,
  \qquad\text{with}\quad \vartheta=\frac{\dot g}{f} .
\end{equation}
To first order, the direction $\beta$ rotates the pair $(f,g)$ at each
point by the angle $\vartheta$. The function $\vartheta$ is continuously
differentiable on $\Pi$ and $\vartheta=O(r)$ at the axis.

We regard $f$, $g$, $q$ and $\vartheta$ as axisymmetric functions on
$\R^3$, so that $\nabla$, $\Delta$ and $\Div$ are the three-dimensional
operators, and we use the sector operators $h_0$ and $h_{-1}$ of
Section~\ref{sec:sectors} at the reference pair. By
\eqref{eq:sector-difference} they differ by the multiplication operator
$d=h_{-1}-h_0=(1-2ra_*)/r^2$, and the two eigenvalue equations are
$h_0f=0$ and $(h_0+d-e_g)g=0$. Differentiating them in the direction
$\beta$ gives
\begin{equation}\label{eq:linearized-orbitals}
  h_0\dot f+2a_*\beta\, f=\dot e_f\, f,\qquad
  (h_0+d-e_g)\,\dot g+2\bigl(a_*-\tfrac1r\bigr)\beta\, g=\dot e_g\, g .
\end{equation}
Taking inner products with $f$ and $g$, respectively, gives
$\dot e_f=2\int_{\R^3}a_*\beta f^2\dd x$ and
$\dot e_g=2\int_{\R^3}(a_*-1/r)\beta g^2\dd x$. The current cancellation
\eqref{eq:reference-amplitude} is the pointwise identity
\begin{equation}\label{eq:zero-current-identity}
   a_*f^2+\bigl(a_*-\tfrac1r\bigr)g^2=0 .
\end{equation}
It shows that the two eigenvalue derivatives are opposite, and we set
$\dot e_f=-\dot e_g=2c_\beta$ with $c_\beta=\int_{\R^3}a_*\beta f^2\dd x$.
Now multiply the first equation in \eqref{eq:linearized-orbitals} by $f$
and the second by $g$, and add. The terms containing $\beta$ cancel by
\eqref{eq:zero-current-identity}, which leaves
\[
   f\,h_0\dot f+g\,(h_0+d-e_g)\,\dot g=2c_\beta\,(f^2-g^2) .
\]
Since $h_0f=0$, the first term equals
$f\,h_0\dot f-\dot f\,h_0f=-\Div(f\nabla\dot f-\dot f\nabla f)$, and
similarly the second term equals $-\Div(g\nabla\dot g-\dot g\nabla g)$.
Inserting \eqref{eq:rotation}, the terms containing $\nabla\vartheta$
cancel, and the sum of the two vector fields is
$-2\vartheta(f\nabla g-g\nabla f)=-2fg\,\vartheta\,\nabla\log q$. We
arrive at
\begin{equation}\label{eq:flux}
 \Div\bigl(fg\,\vartheta\,\nabla\log q\bigr)=c_\beta\,(f^2-g^2) .
\end{equation}
Taking the divergence of $fg\nabla\log q=f\nabla g-g\nabla f$ and using
the reference equations $h_0f=0$ and $(h_0+d-e_g)g=0$, we obtain
$\Div(fg\nabla\log q)=f\Delta g-g\Delta f=fg\,(d-e_g)$. Expanding the
divergence in \eqref{eq:flux} and dividing by $fg$ therefore yields the
transport equation
\begin{equation}\label{eq:transport}
 \nabla\log q\cdot\nabla \vartheta+(d-e_g)\,\vartheta=c_\beta\,(q^{-1}-q)
 \qquad\text{for }r>0 .
\end{equation}
Since $\beta$ is only continuous, the equations
\eqref{eq:linearized-orbitals} hold almost everywhere. The identities
\eqref{eq:flux} and \eqref{eq:transport} contain only first derivatives of
$\vartheta$ and continuous functions, so they hold at every point with
$r>0$.

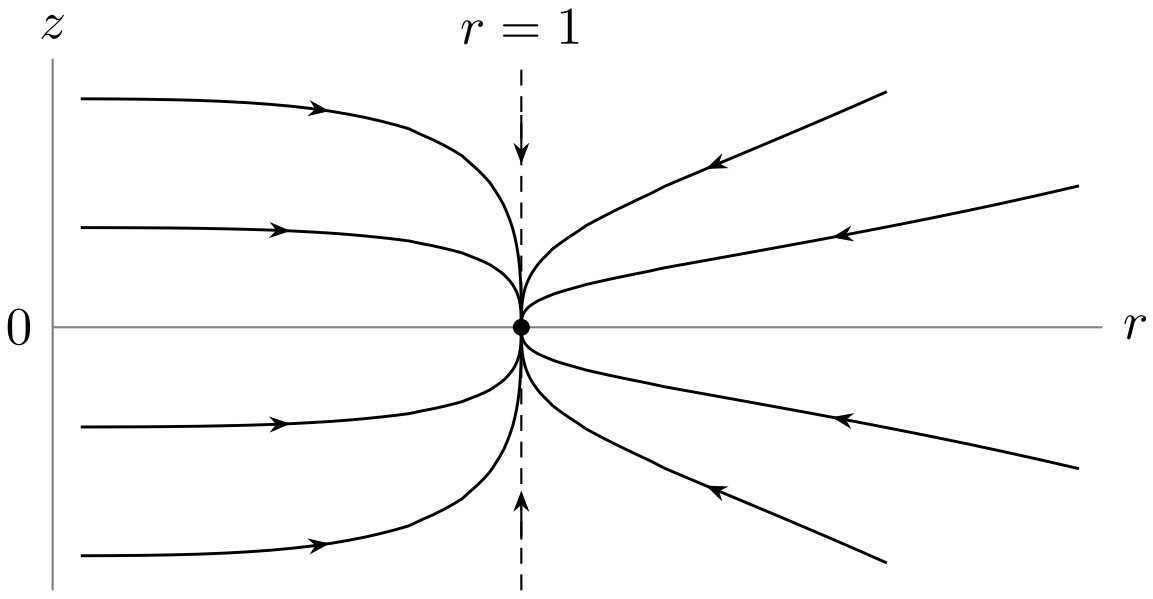
\begin{figure}[tbp]
\centering
\begin{tikzpicture}[
  x=3.1cm,y=1.2cm,font=\small,
  flow/.style={line width=0.55pt,postaction={decorate},
    decoration={markings,mark=at position 0.43 with {\arrow{Stealth[length=4pt]}}}},
  declare function={
    w(\r)=sqrt(\r*\r+0.01);
    h(\r)=exp(0.625*(w(\r)-w(1)))*
      (abs((1-\r)*(1+\r))/(w(\r)+w(1))^2)^(0.3125*w(1));
    flowz(\u)=4*ln(\u+sqrt(1+\u*\u));
  }]
  \draw[thin,gray] (0,-1.45) -- (0,1.48) node[above,black] {$z$};
  \draw[thin,gray] (0,0) -- (2.24,0) node[right,black] {$r$};
  \node[left] at (0,0) {$0$};
  \draw[densely dashed] (1,-1.45) -- (1,1.45) node[above] {$r=1$};
  \foreach \sign in {-1,1} {
    \begin{scope}[yscale=\sign]
      \foreach \offset/\initialz in {-0.94/0.55,-0.94/1.26,1.19/0.78,0.78/1.30} {
        \pgfmathsetmacro{\amplitude}
          {(exp(\initialz/4)-exp(-\initialz/4))/(2*h(1+\offset))}
        \draw[flow] plot[domain=1:0,samples=42,variable=\s]
          ({1+\offset*\s^3},{flowz(\amplitude*h(1+\offset*\s^3))});
      }
      \draw[-{Stealth[length=4pt]}] (1,1.17) -- (1,0.90);
    \end{scope}
  }
  \fill (1,0) circle[radius=1.6pt];
\end{tikzpicture}
\caption{The forward characteristics of the vector field
$\nabla_{r,z}\log q$ in \eqref{eq:reference-ratio}, for $\gamma=1/10$ and
$b=1/4$.
The flow is tangent to the dashed line $r=1$, so the region $0<r<1$ is
invariant under the flow. This is used in Step~1 of the proof of
Proposition~\ref{prop:range}. Every trajectory with $r>0$ approaches the
marked point $(1,0)$, which is used in Step~2, and in Section~\ref{app:axial}.}
\label{fig:q-flow}
\end{figure}

\subsection{The mass difference and the characteristics}
\label{sec:characteristics}

\begin{proof}[Proof of Proposition~\ref{prop:range}]
By Lemma~\ref{lem:duality} it suffices to show that $\beta=0$ for the
direction $\beta$ fixed in Section~\ref{sec:transport}.

\smallskip\noindent\emph{Step 1. Vanishing of $c_\beta$.}
We integrate \eqref{eq:flux} over the cylinder $r<1$. The orbitals $f$
and $g$ have different masses inside this cylinder, and the vector field
$\boldsymbol\Phi=fg\,\vartheta\,\nabla\log q$ has zero normal component on its outer
wall. Indeed, on the line $r=1$, dashed in Figure~\ref{fig:q-flow}, we
have $\partial_r\log q=0$ by \eqref{eq:reference-ratio}, so
$\boldsymbol\Phi\cdot\mathbf e_r=0$.

First apply the divergence theorem on the bounded region
$\varepsilon<r<1$, $-Z<z<Z$. With $Z$ fixed, let $\varepsilon\downarrow0$.
Since $\vartheta=O(r)$, the field $\boldsymbol\Phi=\vartheta(f\nabla g-g\nabla f)$
tends to zero at the axis. The flux through the inner wall
$r=\varepsilon$ therefore tends to zero.

Only the top and bottom caps at $z=\pm Z$ remain. The axial component
$\Phi_z=fg\,\vartheta\,\partial_z\log q$ is integrable because
$fg\,\vartheta=g\dot g\in L^1(\R^3)$ and $|\partial_z\log q|\le b$.
The sum of the integrals of $|\Phi_z|$ over the two caps is therefore
integrable in $Z>0$. Along a sequence of heights $Z\to\infty$, the flux
through each cap tends to zero. Passing to the limit in \eqref{eq:flux}
gives
\[
   c_\beta\int_{r<1}(f^2-g^2)\dd x=0 .
\]
By \eqref{eq:reference-mass}, $g$ has strictly more mass than $f$ inside
this cylinder. The integral is therefore strictly negative, and $c_\beta=0$.

\smallskip\noindent\emph{Step 2. Vanishing of $\vartheta$.}
Starting at any point $(r_0,z_0)$ with $r_0>0$, follow the curve $X$ with
\[
  X(0)=(r_0,z_0),\qquad
  X'(\tau)=\nabla_{r,z}\log q\,(X(\tau))\quad\text{for }\tau\ge0 .
\]
By \eqref{eq:reference-ratio}, the radial component of this vector field
is positive for $r<1$ and negative for $r>1$, and its axial component
$-b\tanh(bz)$ points toward $z=0$. The forward characteristic therefore
converges as $\tau\to\infty$ to the point $(1,0)$ marked in
Figure~\ref{fig:q-flow}. Along $X$, equation \eqref{eq:transport} with
$c_\beta=0$ reads
\[
  \frac{\mathrm d}{\mathrm d\tau}\,\vartheta(X(\tau))
     =(e_g-d)(X(\tau))\;\vartheta(X(\tau)) .
\]
At the limit point, \eqref{eq:reference-amplitude} and $q(1,0)=\sqrt t$
give $d(1,0)=1-2t/(1+t)$. The formula for $e_g$ in
Lemma~\ref{lem:seed}\ref{part:seed-ratio} then gives
\[
                e_g-d(1,0)=\frac{2\gamma}{\sqrt{1+\gamma^2}}+b^2>0 .
\]
By continuity of $d$, the coefficient $e_g-d$ is bounded below by a
positive constant along $X$ for large $\tau$, so any
nonzero initial value would force $|\vartheta(X(\tau))|$ to grow
exponentially. Since $\vartheta$ is bounded near $(1,0)$, we must have
$\vartheta(r_0,z_0)=0$.

\smallskip\noindent\emph{Step 3. Vanishing of $\beta$.}
By Step~2 and \eqref{eq:rotation}, both orbital derivatives $\dot f$ and
$\dot g$ vanish. By \eqref{eq:DT0} it follows that $D_aT_0[\beta]=0$. As
$L_*\beta=\beta-D_aT_0[\beta]=0$, we have $\beta=0$.
\end{proof}
\appendix
\section{Construction and spectral ordering of the reference orbitals}
\label{app:reference}

In this appendix we prove Lemma~\ref{lem:seed}. We first construct planar orbitals and choose an interval of parameters
on which the mass difference changes sign. After fixing the planar
scale $\gamma$, we introduce the axial scale $b$ and prove estimates
uniform in the remaining parameter $k$. This order lets us impose equal
norms without losing the spectral gap.
Throughout, $h_0$ and $h_{-1}$ denote the sector operators
\eqref{eq:sector-operator} for the potentials under construction. In
Sections~\ref{app:planar}--\ref{app:ordering} all functions depend on $r$
only. We
write $s=r^2$ for the squared distance from the axis. This $s$ should not be confused with the perturbation
size $s$ of Section~\ref{sec:stability}, which does not occur in this appendix.
The constants $c$ and $C$ may depend on the parameters fixed so far, as
indicated in each step.
We use the usual Lebesgue measure, including the angular factor $2\pi$
in integrals of orbital amplitudes in cylindrical coordinates. In radial
Rayleigh quotients this common factor is omitted. All operators below are
understood through their standard kinetic-energy forms.

\subsection{Construction of the radial orbital amplitudes}\label{app:planar}

For $\gamma>0$, write $r_\gamma=\sqrt{r^2+\gamma^2}$ and define
\[
 Q_\gamma(r)=\frac{r(\gamma+\sqrt{1+\gamma^2})}{\gamma+r_\gamma}\,
        e^{-\gamma(r_\gamma-\sqrt{1+\gamma^2})},\qquad
 \ell=\frac{Q_\gamma'}{Q_\gamma}=\frac{\gamma(1-r^2)}{r\,r_\gamma}.
\]
Then $Q_\gamma(1)=1$ is the maximum of $Q_\gamma$. For $t>0$, put
$q_t=\sqrt t\,Q_\gamma$, $U=q_t^2/(1+q_t^2)$ and $U_1=U(1)=t/(1+t)$.
Define the planar $m=-1$ orbital energy by
\begin{equation}\label{eq:planar-energy}
  e_{g,t}=\frac{2\gamma}{\sqrt{1+\gamma^2}}+1-2U_1 .
\end{equation}
We seek two positive radial orbital amplitudes $f_t$ and $q_t f_t$ with the
prescribed ratio $q_t$ that solve the planar sector equations
$h_0f_t=0$ and $h_{-1}(q_tf_t)=e_{g,t}\,q_tf_t$ for the azimuthal component
$a_t=U/r$ dictated by the cancellation \eqref{eq:reference-amplitude} and
for a common scalar potential. Since $h_{-1}-h_0=(1-2U)/r^2$ by
\eqref{eq:sector-difference}, eliminating the scalar potential from the
two equations determines the negative logarithmic derivative of $f_t$.
Expanding $h_{-1}(q_t f_t)-q_t h_0 f_t$ and dividing by $q_t f_t$
gives $-(\ell'+\ell^2+\ell/r)-2\ell f_t'/f_t+(1-2U)/r^2=e_{g,t}$.
Hence
\begin{equation}\label{eq:s}
 \sigma_t=-\frac{f_t'}{f_t}=
 \frac{e_{g,t}+\ell'+\ell^2+\ell/r-(1-2U)/r^2}{2\ell}.
\end{equation}
The choice of $e_{g,t}$ makes the numerator vanish at the simple zero
of $\ell$ at $r=1$, since $\ell'(1)=-2\gamma/\sqrt{1+\gamma^2}$.
Canceling the common factor $r-1$ gives a smooth quotient there.
At the axis write $q_t=rB(r^2)$ with $B$ positive and smooth. Thus
$\ell-1/r$ is $r$ times a smooth function of $r^2$, and $U/r^2$ is smooth in $r^2$.
In $\ell'+\ell^2+\ell/r$ the singular part is precisely $1/r^2$.
The numerator in \eqref{eq:s} is consequently smooth in $r^2$ near
zero, and $1/\ell$ is $r$ times a smooth function of $r^2$.
In particular $\sigma_t=r\widehat\sigma(r^2)$ near zero and $f_t$ extends as
a positive smooth function of $r^2$.
We now recover $f_t$ by solving $f_t'=-\sigma_t f_t$. Choosing $f_t(1)=1$
fixes its multiplicative constant and gives
\[
 f_t(r)=\exp\!\left(-\int_1^r \sigma_t(u)\dd u\right).
\]
In the plane take $a_t=U/r$ and
$v_t=\sigma_t^2-\sigma_t'-\sigma_t/r-a_t^2$. Substitution shows that
$f_t$ and $q_tf_t$ are positive solutions of the radial equations in the
sectors $m=0$ and $m=-1$, at energies $0$ and $e_{g,t}$, regular at the axis.
They are square integrable for the parameters chosen below.

\subsection{The limit of small \texorpdfstring{$\gamma$}{gamma} and the mass integrals}
\label{app:mass}

The radial orbital amplitudes depend on the parameters $\gamma$ and $t=q_t(1)^2$. To
choose their values, we study a family in which $t$ approaches $1$ as
$\gamma\downarrow0$. We write
\begin{equation}\label{eq:family}
 t=1+4(1+k)\gamma,\qquad k>0 .
\end{equation}
For fixed $k$, this choice gives a negative leading term $-2k\gamma$ in
the energy $e_{g,t}$ of the $m=-1$ orbital. Later we fix $\gamma$
sufficiently small and vary $k$, and hence $t$, to give the two orbitals
equal norms after axial localization. As $\gamma\downarrow0$, expansion of
\eqref{eq:s} gives, locally uniformly for $r>0$ and uniformly for $k$ in
any compact subinterval of $(0,\infty)$,
\begin{align*}
 (q_t^2-1)/(2\gamma)&\longrightarrow 2k+4-r-r^{-1},
 &e_{g,t}&=-2k\gamma+O(\gamma^2),\\
 \sigma_t&\longrightarrow k-r^{-1}+2/(1+r),
 &f_t&\longrightarrow 4 e^k r e^{-kr}/(1+r)^2 .
\end{align*}
For example, on compact subintervals of $r>0$ the linear term in
$\log Q_\gamma$ is $\gamma(2-r-r^{-1})$. To obtain $\sigma_t$, put
$\ell_0(r)=r^{-2}-1$ and $B_k(r)=2k+4-r-r^{-1}$. Then
$\ell/\gamma\to\ell_0$, $(2U-1)/\gamma\to B_k$, and the numerator of
\eqref{eq:s} divided by $\gamma$ tends to
$-2k+\ell_0'+\ell_0/r+B_k/r^2$. Dividing by $2\ell_0$ and simplifying gives the
displayed limit. Integration from $1$ gives the limit for $f_t$.
The convergence is uniform also near $r=1$, because the numerator of
\eqref{eq:s} and $\ell$, both divided by $\gamma$, are analytic in
$(r,\gamma,k)$ up to $\gamma=0$ and the numerator vanishes on $r=1$. It is
not uniform near $r=0$ or at infinity. We therefore record the endpoint
bounds used for integration and spectral ordering. All bounds below are
uniform for $k$ in a compact subinterval of $(0,\infty)$ and for
sufficiently small $\gamma$.
For the estimates near the axis, set $\bar Q=r/(\gamma+r_\gamma)$,
$\bar U=\bar Q^2/(1+\bar Q^2)$ and
$N_\gamma=\sqrt{r_\gamma(r_\gamma+\gamma)}$. Uniformly for $0<r\le1/2$, we
have $q_t/\bar Q=1+O(\gamma)$ and
$|U-\bar U|\le C\gamma r^2/(r+\gamma)^2$. Directly from \eqref{eq:s},
\[
 \sigma_t+\frac{N_\gamma'}{N_\gamma}=
 -\frac{3r}{2(1-r^2)}-\frac{\gamma r}{2r_\gamma}
 +\frac{e_{g,t}\, r\,r_\gamma}{2\gamma(1-r^2)}
 +\frac{(U-\bar U)\,r_\gamma}{\gamma r(1-r^2)}=O(1).
\]
For the two bounds stated before the display, observe that $q_t/\bar Q=\sqrt t\,(\gamma+\sqrt{1+\gamma^2})\,
e^{-\gamma(r_\gamma-\sqrt{1+\gamma^2})}=1+O(\gamma)$ on $0<r\le1/2$. Hence
$|U-\bar U|\le|q_t^2-\bar Q^2|\le C\gamma\bar Q^2$, and $\bar Q\le r/(r+\gamma)$.
For the identity, note that $1-2\bar U=\gamma/r_\gamma$, so that
$(1-2U)/r^2=\gamma/(r_\gamma r^2)-2(U-\bar U)/r^2$. With
$1/(2\ell)=r\,r_\gamma/(2\gamma(1-r^2))$ and
$\ell'/\ell=-2r/(1-r^2)-1/r-r/r_\gamma^2$ one finds
\[
 \frac{\ell'+\ell^2+\ell/r-\gamma/(r_\gamma r^2)}{2\ell}
 =-\frac{r}{1-r^2}-\frac{r}{2r_\gamma^2}
  +\frac{\gamma(1-r^2)}{2r\,r_\gamma}-\frac{1}{2r(1-r^2)} ,
\]
and $N_\gamma'/N_\gamma=r/(2r_\gamma^2)+1/(2r)-\gamma/(2r\,r_\gamma)$.
Inserting these into \eqref{eq:s} gives the displayed identity. Each term
on its right-hand side is $O(1)$ on $0<r\le1/2$, because
$|e_{g,t}|\le C\gamma$, $r\,r_\gamma\le1$ and $r_\gamma\le r+\gamma$.
We write $\asymp$ if the ratio of the two sides is bounded above
and below by positive constants
uniform in $r$ on the indicated range, in $k$ on the fixed compact
interval, and in all sufficiently small $\gamma>0$.
At $r=1/2$, the positive local limit of $f_t$ and the convergence
$N_\gamma(1/2)\to1/2$ give $f_t(1/2)\asymp N_\gamma(1/2)$.
Since $(\log(f_t/N_\gamma))'=-\sigma_t-N_\gamma'/N_\gamma$, integrating
the preceding bound from $r$ to $1/2$ gives
$f_t(r)\asymp N_\gamma(r)\asymp r+\gamma$ throughout $0<r\le1/2$.
Since $q_t(r)\asymp r/(r+\gamma)$ there, we also obtain $q_t(r)f_t(r)\asymp r$.

For $r\ge2$ we have $\ell<0$,
$|\ell|\asymp\gamma$, $|\ell|\le\gamma$ and $\ell'/\ell\ge0$. Since
$e_{g,t}<0$ and $(2U-1)_+\le C\gamma$, splitting the numerator in
\eqref{eq:s} gives
\begin{equation}\label{eq:kappa}
  \sigma_t\ge\kappa_t-\frac{C}{r^2},\qquad
  \kappa_t=-\frac{e_{g,t}+\gamma^2}{2\gamma}\xrightarrow{\gamma\downarrow0}k .
\end{equation}
Explicitly,
$\sigma_t=e_{g,t}/(2\ell)+\ell'/(2\ell)+\ell/2
+1/(2r)+(2U-1)/(2\ell r^2)$. For $r\ge2$ the first term is at
least $|e_{g,t}|/(2\gamma)$, the second and fourth are nonnegative, the
third is at least $-\gamma/2$, and the last is at least $-C/r^2$, because
$2U-1\le(q_t^2-1)_+\le t-1=4(1+k)\gamma$ and $|\ell|\ge c\gamma$. Adding
these bounds gives \eqref{eq:kappa}.
Hence $f_t$ and $q_tf_t$ decay exponentially, uniformly in these
parameters, and they are square integrable. On the middle range
$1/2\le r\le2$ the locally uniform convergence gives uniform bounds
for both orbital amplitudes.
Also $|q_t^2-1|/\gamma\le C(1+r+r^{-1})$. For $r\le\gamma$ use
$q_t^2\le t$ and $1/r\ge1/\gamma$. For $r>\gamma$ use
$1-r/(\gamma+r_\gamma)\le C\gamma/r$ and
$|1-\exp[-\gamma(r_\gamma-\sqrt{1+\gamma^2})]|\le C\gamma(1+r)$
in the formula for $Q_\gamma$.

With $w_k=r^3e^{-2kr}/(1+r)^4$, these bounds provide an integrable
majorant, and dominated convergence gives, for $J=(0,1)$ or
$(0,\infty)$,
\begin{equation}\label{eq:mass-limit}
 \frac1{2\gamma}\int_J(q_t^2-1)f_t^2\, r\dd r
 \longrightarrow 16e^{2k}\int_J(2k+4-r-r^{-1})\,w_k\dd r .
\end{equation}
The convergence is uniform for $k$ in compact subintervals of
$(0,\infty)$. The majorant depends only on the subinterval, so the integrals over
$(0,\varepsilon)\cup(\varepsilon^{-1},\infty)$ are uniformly small when $\varepsilon$ is small.
On $[\varepsilon,\varepsilon^{-1}]$ the integrands converge uniformly.
The left-hand side is, up to the factor $4\pi\gamma$, the planar mass
difference $\int(|q_tf_t|^2-f_t^2)\dd x$ over the disk $r<1$ or over the
whole plane. For $J=(0,\infty)$ the limiting integral is negative for
small $k$, since the negative $r$ moment grows as $1/(2k)$ and the
positive terms grow at most logarithmically. For
$2k\le1$, since $r^3/(1+r)^4\le\min\{1,r^{-1}\}$,
$\int_0^\infty w_k\dd r\le1+\int_1^\infty r^{-1}e^{-2kr}\dd r
\le2+\log(1/(2k))$ (split the last integral at $r=1/(2k)$), and
$\int_0^\infty r\,w_k\dd r\ge(1/16)\int_1^\infty e^{-2kr}\dd r
=e^{-2k}/(32k)$. Hence the limiting integral is at most
$(2k+4)(2+\log(1/(2k)))-e^{-2k}/(32k)$, which tends to $-\infty$ as
$k\downarrow0$. To determine the sign for
large $k$, we substitute $r=y/k$ in the integral
$\int_0^\infty (2k+4-r-r^{-1})w_k(r)\dd r$ from \eqref{eq:mass-limit}.
The leading term as $k\to\infty$ is
\[
 k^{-3}\int_0^\infty (2-y^{-1})\,y^3e^{-2y}\dd y = \frac{1}{2k^3}.
\]
More precisely, after the substitution the integrand converges
pointwise and is dominated for $k\ge1$, so $k^3$ times the integral tends
to $\tfrac12$ by dominated convergence.
Fix a parameter interval $[k_-,k_+]\subset(0,\infty)$ such that the limiting
integral is negative at $k_-$ and positive at $k_+$. This interval is
chosen before $\gamma$. The limiting integral over $(0,1)$ is positive
for every $k>0$. To see this, observe that $(1-r)w_k$ vanishes at both
endpoints.
Adding one third of its derivative to the integrand therefore preserves
the integral and cancels the term $-w_k/r$. Indeed,
\[
 (2k+4-r-r^{-1})\,w_k + \frac{1}{3}\frac{\mathrm d}{\mathrm d r}\bigl[(1-r)w_k\bigr]
 = \left(\frac{2k(2+r)}{3}+\frac{4+3r(3-r)}{3(1+r)}\right)w_k .
\]
Both terms in parentheses are positive for $0<r<1$, as is $w_k$. Thus
the restricted mass difference is positive uniformly for
$k\in[k_-,k_+]$, for each sufficiently small fixed $\gamma$.

\subsection{Planar ordering}\label{app:ordering}

We show that, for small $\gamma$, $f_t(r)$ and $q_t(r)f_t(r)e^{-i\theta}$
are the two lowest planar orbitals, with gaps uniform in $k\in[k_-,k_+]$.
As in Section~\ref{sec:sectors}, a planar function in the sector $m$ has the form $e^{im\theta}u(r)$.
Let $\psi$ denote the positive radial eigenfunction and $e$ its energy.
Thus $(\psi,e)=(f_t,0)$ in sector $m=0$ and
$(\psi,e)=(q_tf_t,e_{g,t})$ in sector $m=-1$. Unlike in Section~\ref{sec:linear}, the amplitude for $m=-1$ is not lifted.
The \emph{ground-state transform} consists of
writing the trial orbital amplitude $u$ as $u=\psi\zeta$. Using $h_m\psi=e\psi$ and
integrating by parts gives
$\langle u,(h_m-e)u\rangle=\int_0^\infty|\zeta'(r)|^2\psi(r)^2r\dd r$.
For either sector, write $w_{\psi}(r)=r\psi(r)^2$ for the radial weight.
The spectral gap above $e$ is the inverse of the best
Poincar\'e constant for $w_{\psi}$. To bound this constant for
either weight, take $\zeta(1)$ as a reference
value. The difference $\zeta(r)-\zeta(1)$ vanishes at $r=1$, so we can
apply the weighted Hardy inequality \cite{Muck} on $(0,1)$ and
$(1,\infty)$ separately. Adding the two estimates gives
\[
 \int_0^\infty |\zeta(r)-\zeta(1)|^2\,w_{\psi}(r)\dd r
 \le 4\max\{B_+,B_-\}\int_0^\infty |\zeta'(r)|^2\,w_{\psi}(r)\dd r ,
\]
where
\[
 B_+=\sup_{x>1}\int_x^\infty w_{\psi}(r)\dd r\int_1^x\frac{\dd r}{w_{\psi}(r)},\qquad
 B_-=\sup_{0<x<1}\int_0^x w_{\psi}(r)\dd r\int_x^1\frac{\dd r}{w_{\psi}(r)}.
\]
Choose a fixed $R>2$ so that $(\log w_{\psi})'\le-c$ on $r\ge R$ by
\eqref{eq:kappa} (the logarithmic derivative of the second weight
adds $2\ell\le0$). For $x\ge R$ integration gives
$\int_x^\infty w_{\psi}(r)\dd r\le w_{\psi}(x)/c$ and
$\int_R^x\dd r/w_{\psi}(r)\le1/(c\,w_{\psi}(x))$. The integral of $1/w_{\psi}$
on $[1,R]$ is uniformly bounded. Near zero
$w_{\psi}(r)\asymp r^3$ for $m=-1$ and $w_{\psi}(r)\asymp r(r+\gamma)^2$ for $m=0$.
The latter gives a left Hardy product $O(x^2)$ for $x\ge\gamma$ and
$O(x^2[1+\log(\gamma/x)])$ for $x<\gamma$. On the remaining interval
$\tfrac12\le r\le R$, both weights converge uniformly to positive limits
as $\gamma\downarrow0$, so they are bounded above and bounded away from
zero, uniformly in $k\in[k_-,k_+]$. These
estimates bound both constants uniformly. Taking the weighted mean of $\zeta$ in place of
$\zeta(1)$ can only decrease the left-hand side, giving the Poincar\'e
bound.

The sector gaps therefore exceed a fixed positive constant, whereas
$|e_{g,t}|=O(\gamma)$. The operators $h_m$ of the other sectors exceed
$h_0$ by $(m^2+2mU)/r^2\ge c/r^2$ for $m\notin\{0,-1\}$, since $U\le U_1<1$.
For clarity, let $\hat f_t=f_t/\|f_t\|_{2}$ and take $A=\{1/2<r<2\}$.
The bounds above give $\|\mathbf1_A\hat f_t\|_{2}\ge c_A>0$ uniformly.
Let $w$ be the radial orbital amplitude of a normalized trial function
in sector $m$, and write
$w=\alpha\hat f_t+w^\perp$ with $w^\perp\perp\hat f_t$. The sector-zero form is
at least $\delta_{\rm pl}\|w^\perp\|_{2}^2$, where $\delta_{\rm pl}>0$
is a common lower bound for the two radial sector gaps. If
$\|w^\perp\|_{2}\ge c_A/4$ this gives a uniform positive lower bound.
Otherwise $|\alpha|\ge3/4$ and
$\|\mathbf1_Aw\|_{2}\ge|\alpha|c_A-\|w^\perp\|_{2}\ge c_A/2$.
On $A$ the additional potential is at least $c/4$, so it gives a
uniform positive lower bound in this case as well. This argument uses
the sector-zero form evaluated at the same $w$.
The comparisons extend from smooth functions supported off the axis
by form closure. To see the core property, take a logarithmic cutoff
from $r=\varepsilon^2$ to $r=\varepsilon$. It costs
$O(1/|\log\varepsilon|)$ in the transverse Dirichlet integral for a
bounded smooth compactly supported function. Angular projection
preserves this approximation. The same core argument applies in three
dimensions with a further compact cutoff in $z$. Fix
$\gamma$ so small that these conclusions hold for all $k\in[k_-,k_+]$
and $|e_{g,t}|<\tfrac14\min\{\delta_{\rm pl},2\omega_1\}$, where
$\omega_1=U_1(1-U_1)\to1/4$ uniformly. Also require that,
by \eqref{eq:mass-limit}, the planar mass difference over the
whole plane is negative at $k_-$ and positive at $k_+$, while the one
over the disk $r<1$ is positive for every $k\in[k_-,k_+]$. For this choice of
$\gamma$, the two lowest planar eigenvalues are $e_{g,t}<0$ and $0$,
and both are simple. The rest of the planar spectrum lies in
$[c,\infty)$ for some $c>0$ independent of $k\in[k_-,k_+]$.

\subsection{Axial localization}\label{app:axial}

For $b>0$ put $q=q_t\sech(bz)$ and $U_b=q^2/(1+q^2)$, and set
$\omega(r)=U(1-U)/r^2$ and $\omega_1=\omega(1)=U_1(1-U_1)$. We seek a
positive function $f_{t,b}$ such that $f_{t,b}$ and $qf_{t,b}$ solve the
two sector equations for the azimuthal component $a_*=U_b/r$ and a common scalar
potential. As in the plane, eliminating the scalar potential leaves a
first-order equation for $\log f_{t,b}$. It is a transport equation along
the flow of $\nabla_{r,z}\log q$, and we solve it by integrating along
the flow lines, which all converge to the maximum $(1,0)$ of $q$. Starting at
any point $(r,z)$ with $r>0$, follow the vector field
$\nabla_{r,z}\log q$ as the parameter $\tau$ increases from zero. These trajectories form the forward flow shown in Figure~\ref{fig:q-flow}. In coordinates they
satisfy
\[
 (r_0,z_0)=(r,z),\qquad
 \frac{\mathrm d r_\tau}{\mathrm d\tau}=\ell(r_\tau),\qquad
 \frac{\mathrm d z_\tau}{\mathrm d\tau}=-b\tanh(bz_\tau).
\]
The sign of $\ell$ drives $r_\tau$ toward $1$ from either side, and the
axial equation gives $\sinh(bz_\tau)=\sinh(bz)e^{-b^2\tau}$. Thus
$(r_\tau,z_\tau)\to(1,0)$ as $\tau\to\infty$. With
$\Theta_\tau=\tanh^2(bz_\tau)$, integrate along the trajectory from
$(r,z)$ to define
\begin{equation}\label{eq:Lambda}
 \Lambda(r,z)=\int_0^\infty
   \frac{\omega(r_\tau)\,\Theta_\tau}{1-U(r_\tau)\,\Theta_\tau}\dd \tau,\qquad
 f_{t,b}=f_t\cosh(bz)\,e^{-\Lambda}.
\end{equation}
The integral converges because $\Theta_\tau$ decays like
$e^{-2b^2\tau}$. Starting at $(r_{\tau'},z_{\tau'})$ amounts to following
the same trajectory from $\tau=\tau'$ onward. Thus
$\Lambda(r_{\tau'},z_{\tau'})$ is the integral above with lower limit
$\tau'$. Differentiating at $\tau'=0$ gives the transport identity for
$\Lambda$ (we show below that $\Lambda$ is smooth),
\begin{equation}\label{eq:J-transport}
 \ell(r)\,\partial_r\Lambda-b\tanh(bz)\,\partial_z\Lambda
 =-\frac{\omega(r)\,\Theta_0}{1-U(r)\,\Theta_0}.
\end{equation}
Set $a_*=U_b/r$ and $v_*=\Delta f_{t,b}/f_{t,b}-a_*^2$. The $m=0$ sector
equation is $h_0f_{t,b}=0$. The $m=-1$ sector equation,
$h_{-1}(qf_{t,b})=(e_{g,t}+b^2)\,qf_{t,b}$, follows from
\[
 2\nabla\log q\cdot\nabla\log f_{t,b}
   =-\frac{\Delta q}{q}+\frac{1-2U_b}{r^2}-e_{g,t}-b^2 .
\]
To verify this identity, note that by \eqref{eq:s} the planar value of half the right-hand side is
$-\ell\sigma_t$. Since
$\partial_z^2\sech(bz)=b^2(2\tanh^2(bz)-1)\sech(bz)$ and
$(U-U_b)/r^2=\omega(r)\Theta_0/(1-U\Theta_0)$, half the right-hand side
differs from its planar value by
$\Theta_0[\omega(r)/(1-U\Theta_0)-b^2]$. Substituting
$f_{t,b}=f_t\cosh(bz)e^{-\Lambda}$ and using the transport equation
\eqref{eq:J-transport} for $\Lambda$, we obtain
\[
 \nabla\log q\cdot\nabla\log f_{t,b}
 =-\ell\sigma_t+\Theta_0\left(\frac{\omega(r)}{1-U\Theta_0}-b^2\right).
\]
The first term is the planar value, and the second is precisely the
correction computed above.

\smallskip\noindent\emph{Smooth dependence of the flow, including at the axis.}
From here on $\gamma$ is fixed, $k\in[k_-,k_+]$ and $0<b\le1$.
The equation $r_\tau'=\ell(r_\tau)$ for the radial flow contains a factor
$1/r_\tau$. Passing to the squared radius $S_\tau=r_\tau^2$, with initial
value $s=r^2$, cancels this factor and gives
\[
 S'_\tau=(1-S_\tau)\varpi(S_\tau),\qquad
 \varpi(s)=2\gamma/\sqrt{s+\gamma^2},\qquad S_0=s.
\]
This smooth equation extends across $s=0$. Each solution starting at
$s\ge0$ stays between $s$ and $1$. Write $\alpha=\varpi(1)$ and define
\[
 \mathcal L(s)=(s-1)\exp\left(\int_1^s
      \frac{\alpha/\varpi(u)-1}{u-1}\,\dd u\right).
\]
The integrand is smooth at $1$. We have $\mathcal L(1)=0$, $\mathcal L'(1)=1$ and
$\mathcal L'(s)(s-1)\varpi(s)=\alpha\mathcal L(s)$, so $\mathcal L'>0$. Consequently
\[
 S_\tau=\mathcal L^{-1}\bigl(e^{-\alpha\tau}\mathcal L(s)\bigr).
\]
On each interval $0\le s\le R^2$ the arguments stay in a compact
interval on which this inverse extends smoothly. The mean value theorem
and repeated differentiation give, for every integer $j\ge1$,
\begin{equation}\label{eq:flow-der}
 |S_\tau-1|\le C_R e^{-\alpha\tau},\qquad
 |\partial_s^j S_\tau|\le C_{R,j}e^{-\alpha\tau}.
\end{equation}
These bounds include one-sided initial data at $s=0$ by the same smooth
extension. They also give the compact estimates uniformly in $k$, since
the radial flow is independent of $k$.

\smallskip\noindent\emph{The axial factor and its smooth correction.}
Write $\widehat U(s)=U(\sqrt{s})$ and
$\widehat\omega(s)=\omega(\sqrt{s})$. Both are smooth at $s=0$ since
$q_t/r$ is smooth in $s$. Set
\[
 \Upsilon(s,\Theta)=\frac{\widehat\omega(s)\Theta}{1-\widehat U(s)\Theta},\qquad
 Y_\tau=e^{-2b^2\tau}\sinh^2(bz),\quad\text{so that}\quad
 \Theta_\tau=\frac{Y_\tau}{1+Y_\tau}.
\]
The denominator of $\Upsilon$ is at least $1-U_1$, uniformly positive
for $k\in[k_-,k_+]$. Freezing the radial flow at $s=1$ gives, by substituting
$\dd\tau=-\dd Y/(2b^2Y)$,
\[
 \Lambda_1(z)=\int_0^\infty\Upsilon(1,\Theta_\tau)\dd\tau
 =\frac{U_1}{2b^2}
   \log\bigl(1+(1-U_1)\sinh^2(bz)\bigr).
\]
Define $\widetilde\Lambda(s,z)=\Lambda(\sqrt{s},z)-\Lambda_1(z)$. Its integrand is
$\Upsilon(S_\tau,\Theta_\tau)-\Upsilon(1,\Theta_\tau)$. By \eqref{eq:flow-der}, every derivative
of this difference in $s$ and in its argument $\Theta$, including order zero,
is $O_{R,j,l}(e^{-\alpha\tau})$ on $0\le s\le R^2$, $0\le\Theta\le1$.
For zero $s$ derivatives this follows by subtracting at $1$ and applying
the mean value theorem. Each term after positive-order $s$ differentiation
contains a derivative of $S_\tau$.

On compact $z$ intervals the derivatives of $\Theta_\tau$ of every fixed
order in $z$ are bounded uniformly in $\tau$, by its explicit formula.
The preceding exponential majorant thus permits differentiation under
the integral to every order, also for $s$ in a neighborhood of zero.
This proves that $\Lambda$ is locally a smooth function of $(r^2,z)$.
For the global estimates below we also need
\begin{equation}\label{eq:D-bounds}
 |\partial_s^j\partial_z^l\widetilde\Lambda(s,z)|\le C_{R,j,l} b^l
 \qquad(0\le s\le R^2,\ z\in\R,\ j\ge0,\ 0\le l\le2).
\end{equation}
To prove these bounds, put $y_\tau=e^{-b^2\tau}\sinh(bz)$, so that $Y_\tau=y_\tau^2$
and $\Theta_\tau=y_\tau^2/(1+y_\tau^2)$. Then
$|\partial_z y_\tau|\le b\sqrt{1+y_\tau^2}$ and
$\partial_z^2 y_\tau=b^2y_\tau$, so $|\partial_z^l\Theta_\tau|\le C_l b^l$ for $l=1,2$.
The chain rule and the same exponential majorant give \eqref{eq:D-bounds}.
Here $C_{R,j,l}$ depends neither on $b\in(0,1]$ nor on $k\in[k_-,k_+]$,
since \eqref{eq:flow-der} involves neither, and $\widehat\omega$,
$\widehat U$, their $s$-derivatives on $[0,R^2]$ and $1/(1-U_1)$ are
bounded uniformly in $k\in[k_-,k_+]$.
On compact $(s,z)$ sets, $\widetilde\Lambda$ and its derivatives through order two
tend uniformly to zero as $b\downarrow0$, uniformly in $k$. For
$l\ge1$ this follows from \eqref{eq:D-bounds}. For $l=0$ use
$\Upsilon(s,0)=0$ and $\Theta_\tau=O(b^2)$ there, including after differentiation
in $s$. In particular the convergence holds in Cartesian coordinates at
the axis as well.

Define the axial factor $\zeta_b(z)=\cosh(bz)e^{-\Lambda_1(z)}$.
On each compact $z$-interval, expanding the logarithm in the formula
for $\Lambda_1$ at $bz=0$ gives
$\Lambda_1(z)=\tfrac12\omega_1z^2+O(b^2)$ in $C^2$ as $b\downarrow0$.
Thus $\zeta_b\to e^{-\omega_1z^2/2}$ in $C^2$ on the same interval.
Using $\widetilde\Lambda\to0$ and $q=q_t\sech(bz)$, we obtain
\begin{equation}\label{eq:compact-limit}
 f_{t,b}=f_t\zeta_b e^{-\widetilde\Lambda}\longrightarrow
 f_t e^{-\omega_1z^2/2},\qquad q\longrightarrow q_t .
\end{equation}
For $f_{t,b}$ this convergence is locally $C^2$ in $(s,z)$, and for
$q/r$ it holds in the same coordinates.

\smallskip\noindent\emph{Smooth Cartesian potentials and global boundedness.}
The function $f_{t,b}$ is positive and smooth in $(s,z)$.
Consequently $\Delta f_{t,b}/f_{t,b}$ is smooth across the entire axis,
since the transverse Laplacian on a function of $s$ is
$4\partial_s+4s\partial_s^2$. Moreover $q=rB_b(s,z)$, with $B_b>0$
smooth, and
\[
 a_*\et=\frac{B_b^2}{1+sB_b^2}(-x_2,x_1,0),\qquad
 a_*^2=s\left(\frac{B_b^2}{1+sB_b^2}\right)^2 .
\]
These formulas give smooth Cartesian extensions of the vector potential
and its squared length. The explicit $Q_\gamma$ shows that
$q/p\le C_b e^{-c_b|x|}$ and $q/r$ is bounded, so $a_*\et$ is bounded.
This proves $v_*=\Delta f_{t,b}/f_{t,b}-a_*^2\in C^\infty(\R^3)$.
We next establish global boundedness.

Here and in the next paragraph $b>0$ is fixed. Since $\widehat\omega$ and
$\widehat U$ are bounded and $1-\widehat U(s)\Theta\ge1-U_1>0$, the derivatives
$\partial_\Theta\Upsilon$ and $\partial_\Theta^2\Upsilon$ are bounded for $s\ge0$ and $0\le\Theta\le1$.
To control $\partial_z\Lambda$ and $\partial_z^2\Lambda$ for arbitrary
$r,z$, we first bound the $z$-derivatives of $\Theta_\tau$. Direct differentiation gives
\[
 |\partial_z^2\Theta_\tau|+|\partial_z\Theta_\tau|^2
 \le C b^2\left(e^{-2b^2\tau}+\frac{Y_\tau}{(1+Y_\tau)^2}\right).
\]
Here we used $(\partial_z Y_\tau)^2=4b^2Y_\tau(e^{-2b^2\tau}+Y_\tau)$ and
$\partial_z^2 Y_\tau=2b^2(e^{-2b^2\tau}+2Y_\tau)$. Both terms on the right of the
bound have $\tau$-integrals bounded by a constant after multiplication
by $b^2$. Also $\partial_z\Theta_\tau$ has constant sign for fixed $z$ and
$\int_0^\infty\Theta_\tau\dd\tau=b^{-2}\log\cosh(bz)$, so
$\int_0^\infty|\partial_z\Theta_\tau|\dd\tau\le b^{-1}$.
The chain rule in \eqref{eq:Lambda} now gives
$|\partial_z\Lambda|\le C/b$ and $|\partial_z^2\Lambda|\le C$ for all $r,z$.

On $r\le2$, \eqref{eq:D-bounds} bounds $\partial_r^2\Lambda$,
$\partial_r\Lambda$ and $r^{-1}\partial_r\Lambda=2\partial_s\widetilde\Lambda$.
On $r\ge2$ the function $|\ell|$
is bounded below for fixed $\gamma$. Rearrange \eqref{eq:J-transport} as
\[
 \ell\,\partial_r\Lambda=b\tanh(bz)\,\partial_z\Lambda-\Upsilon(r^2,\Theta_0).
\]
The right side is bounded. Differentiating in $z$ and using the axial
estimates gives a bound for $\partial_z\partial_r\Lambda$.
Differentiating the same identity in $r$ now bounds $\partial_r^2\Lambda$,
since $\ell'$ and $\partial_r\Upsilon(r^2,\Theta_0)$ are bounded there by the
formulas for $\ell$, $U$ and $\omega$.
Finally $\sigma_t,\sigma_t',\sigma_t/r$ are bounded for fixed $\gamma$.
Near zero and one this follows from the removable singularities above,
and on $r\ge2$ from \eqref{eq:s}, the lower bound on $|\ell|$, and
bounded derivatives of $U,\ell$. We have
$\partial_r\log f_{t,b}=-\sigma_t-\partial_r\Lambda$ and
$\partial_z\log f_{t,b}=b\tanh(bz)-\partial_z\Lambda$. Thus
\begin{align*}
 v_*&=\partial_r^2\log f_{t,b}+r^{-1}\partial_r\log f_{t,b}+\partial_z^2\log f_{t,b}\\
    &\quad+(\partial_r\log f_{t,b})^2+(\partial_z\log f_{t,b})^2-a_*^2
\end{align*}
is bounded on $\R^3$. This argument allows the bound to depend on $b$.

\smallskip\noindent\emph{A common majorant and equal normalization.}
Choose an annulus $r_-\le r\le r_+$ with $0<r_-<1<r_+$ on which
$\omega\ge\omega_0>0$ for all $k\in[k_-,k_+]$. Let $\tau_0$ be the first time
the trajectory reaches this annulus, with $\tau_0=0$ if it starts there.
If $r<r_-$, the squared radius $S_\tau=r_\tau^2$ satisfies
$S'_\tau=(1-S_\tau)\varpi(S_\tau)$. The right-hand side has a positive
minimum on $[0,r_-^2]$, so the time to reach $r_-^2$ is uniformly bounded.
If $r>r_+$, then $r'_\tau=\ell(r_\tau)\le -c<0$ until the trajectory
reaches $r_+$, so $\tau_0\le (r-r_+)/c$. Thus $\tau_0\le C(1+r)$ in all cases.
The axial equation gives $|z-z_{\tau_0}|\le b\tau_0$.
The contribution to \eqref{eq:Lambda} from $0\le\tau<\tau_0$ is nonnegative.
For $\tau\ge\tau_0$, the trajectory stays in the annulus and
$\omega(r_\tau)\ge\omega_0$. Hence
\[
 \Lambda(r,z)\ge\omega_0\int_{\tau_0}^\infty\Theta_\tau\dd\tau
      =\omega_0 b^{-2}\log\cosh(bz_{\tau_0}).
\]
Applying the $1$-Lipschitz bound for $u\mapsto\log(\cosh u)$ at
$bz$ and $bz_{\tau_0}$ and using $b|z-z_{\tau_0}|\le b^2\tau_0$, we obtain
$f_{t,b}\le f_t e^{b^2\tau_0}\cosh(bz_{\tau_0})^{1-\omega_0/b^2}$.
For any fixed $\nu>0$, the last factor is at most
$C_\nu e^{-\nu|z_{\tau_0}|}$ for all sufficiently small $b$. Since
$\log\cosh u\ge c\min\{u^2,|u|\}$, the power is bounded by a Gaussian
for $|bz_{\tau_0}|\le1$ and by $e^{-c'|z_{\tau_0}|/b}$ for $|bz_{\tau_0}|\ge1$. Together with the radial decay this proves
\begin{equation}\label{eq:F-decay}
 0<f_{t,b}(r,z)\le C e^{-\epsilon r-\nu|z|}.
\end{equation}
Here $\epsilon>0$ and $C$ are uniform in $k$ and small $b$, since
$(b^2+\nu b)\tau_0\le C(b^2+\nu b)(1+r)$ can be absorbed into the planar
decay. Both $f_{t,b}$ and $q f_{t,b}e^{-i\theta}$ are smooth
Cartesian $L^2$ solutions, the latter by
$q e^{-i\theta}=(x_1-ix_2)B_b$.
To see that they belong to the operator domain, test their equations with
expanding cutoffs. This first gives a global magnetic gradient bound,
hence an ordinary $H^1$ bound since $a_*$ is bounded. The equation
then gives $\Delta u\in L^2$, hence $u\in H^2$, for $u=f_{t,b}$ and $u=qf_{t,b}e^{-i\theta}$.

For $J=(0,1)$ or $(0,\infty)$ the integral of
$(q^2-1)f_{t,b}^2$ over $\{r\in J\}$ tends to
\[
 2\pi\sqrt{\pi/\omega_1}\int_J(q_t^2-1)f_t^2 r\dd r .
\]
This follows from \eqref{eq:compact-limit} and \eqref{eq:F-decay}.
Cutting off a common tail gives uniform convergence on $[k_-,k_+]$.
For fixed $b$ the same domination and the flow formula give continuity
in $k$. At fixed $(r,z)$ the values $f_t(r)$ and $q$
depend continuously on $k$, because the numerator of \eqref{eq:s} is
smooth in $(r,k)$ and vanishes at $r=1$ for every $k$. So does the
integrand of \eqref{eq:Lambda}, because the flow does not depend on $k$.
This integrand is at most $C\Theta_\tau$ with $C$ independent of $k\in[k_-,k_+]$,
and $\int_0^\infty\Theta_\tau\dd\tau<\infty$. Dominated convergence in
$\tau$, and then in $x$ with the majorant \eqref{eq:F-decay}, shows that
$\|f_{t,b}\|_2$ and $\|qf_{t,b}\|_2$ are continuous on $[k_-,k_+]$. The full integral therefore changes sign between $k_-$ and
$k_+$, while the restricted integral remains strictly positive uniformly
on $[k_-,k_+]$. For each sufficiently small $b$ we can choose $k\in[k_-,k_+]$ for
which $\|q f_{t,b}\|_2=\|f_{t,b}\|_2$. We establish the ordering
uniformly on $[k_-,k_+]$ before making this final choice.

\subsection{Three-dimensional ordering}\label{app:three}
In this subsection energies are measured before any normalization of the
orbitals, that is, for arbitrary $k\in[k_-,k_+]$. All bounds below
are uniform in $k\in[k_-,k_+]$. Write $h_m^b$ for the three-dimensional sector operator and
$\mathfrak h_m^b$ for its form, suppressing $k$. The positive
orbital amplitudes $f_{t,b}$ and $qf_{t,b}$ give the ground-state energies
$0$ and $e_b=e_{g,t}+b^2$ in the sectors $m=0$ and $m=-1$, respectively. This follows from the ground-state transform of
Section~\ref{app:ordering}. If $w>0$ solves
$h_m^b w=ew$ on $r>0$, integration by parts gives, for compactly supported
test functions $u$ (amplitudes of smooth functions with
compact support in $\{r>0\}$),
\begin{equation}\label{eq:positive-transform}
 \mathfrak h_m^b[u]-e\|u\|_{2}^2
 =\int w^2\bigl|\nabla_{r,z}(u/w)\bigr|^2\,2\pi r\dd r\dd z .
\end{equation}
The corresponding lower bound extends by the core argument in
Section~\ref{app:ordering}. We next prove a positive lower bound
on the orthogonal complement of each orbital, uniform in small $b$.
There are two distinct regions in which mass could escape.

\smallskip\noindent\emph{Large transverse radius.}
Set $d=(1-2U_b)/r^2$, so that $d=h_{-1}^b-h_0^b$ as in Section~\ref{sec:transport}. For any $\eta>0$ let $w=f_{t,b}q^{-\eta}$.
The equations for $f_{t,b}$ and $qf_{t,b}$ give
\[
 \Delta\log q+2\nabla\log f_{t,b}\cdot\nabla\log q
     =d-e_b-|\nabla\log q|^2.
\]
On orbital amplitudes $h_0^b=-\Delta+\Delta f_{t,b}/f_{t,b}$ and
$h_{-1}^b=h_0^b+d$, with $\Delta=\partial_r^2+r^{-1}\partial_r+\partial_z^2$.
Since $\log w=\log f_{t,b}-\eta\log q$, we get
$h_0^bw/w=\eta\bigl(\Delta\log q+2\nabla\log f_{t,b}\cdot\nabla\log q\bigr)
-\eta^2|\nabla\log q|^2$, and $|\nabla\log q|^2=\ell^2+b^2\tanh^2(bz)$.
Substituting this identity in $h_{-1}^bw/w$ yields
\[
 \frac{h_{-1}^bw}{w}
 =(1+\eta)d-\eta e_b
   -\eta(1+\eta)\bigl(\ell^2+b^2\tanh^2(bz)\bigr).
\]
Use $\eta=\kappa_t/\gamma>0$. Since
$e_{g,t}=-2\gamma\kappa_t-\gamma^2$ and $|\ell|\le\gamma$ for $r\ge2$,
the planar contribution $-\eta e_{g,t}-\eta(1+\eta)\ell^2$ is at
least $\kappa_t^2$. The remaining error is bounded below by
$-C(b^2+r^{-2})$, with $\gamma$ fixed and $k\in[k_-,k_+]$.
For the sector $m=0$ one simply subtracts $d$, whose absolute value is
at most $1/r^2$. Since $\inf_{k\in[k_-,k_+]}\kappa_t>0$, there are $\delta_{\rm rad}>0$ and
$R_*>2$ such that both quotients are at least $\delta_{\rm rad}$ on $r>R_*$ for
all sufficiently small $b$. For test functions supported there, the calculation in
\eqref{eq:positive-transform} with $e$ replaced inside the integral by
$h_m^bw/w$ gives $\mathfrak h_m^b[u]\ge \delta_{\rm rad}\|u\|_{2}^2$.
Only positivity and local regularity of $w$ on the support of the
test function enter this calculation. By approximation in the form
norm, this bound holds for every $u$ in the form domain supported in
$\{r\ge R'\}$ with $R'>R_*$. The same remark applies to the lower bounds
below.

\smallskip\noindent\emph{Large axial distance at bounded radius.}
Fix $R\ge R_*$. On $r\le2R$, we use $\log f_{t,b}=\log f_t+\log\zeta_b-\widetilde\Lambda$.
The bounds \eqref{eq:D-bounds} control $\partial_r^2\log f_{t,b}+r^{-1}\partial_r\log f_{t,b}$
uniformly here, including on the axis. To estimate $\partial_z\log f_{t,b}$,
put $\varsigma=\tanh(bz)$.
Differentiating the formula for $\zeta_b$ gives
\[
 (\log\zeta_b)'=b\varsigma-\frac{\omega_1}{b}\frac{\varsigma}{1-U_1\varsigma^2}.
\]
The absolute value of the fraction is at least $|\varsigma|$. Its derivative
with respect to $\varsigma$ is uniformly bounded since $1-U_1\varsigma^2\ge1-U_1>0$.
Using $\partial_z \varsigma=b(1-\varsigma^2)$, we obtain $|\partial_z^2\log f_{t,b}|\le C_R$ and
$|\partial_z\log f_{t,b}|\ge c\min\{|z|,b^{-1}\}-C_R b$, since $\partial_z\widetilde\Lambda=O_R(b)$.
The formula for $v_*$ now gives
\begin{equation}\label{eq:axial-barrier}
 v_*(r,z)\ge c'\min\{z^2,b^{-2}\}-C_R\qquad (r\le2R).
\end{equation}
In particular, after choosing a sufficiently large $Z$ and then
restricting $b$ further, all sector forms are at least $\delta_{\rm rad}\|u\|_{2}^2$
on functions supported where $r\le2R$ and $|z|\ge Z$. The angular
term $(m/r+a_*)^2$ is nonnegative.

Choose smooth radial cutoffs $\chi_<^2+\chi_>^2=1$ subordinate to
$r<2R$ and $r>R$, with $\sum|\nabla\chi_{j}|^2\le C/R^2$.
The localization identity
\[
 \mathfrak h_m^b[u]=\sum_{j}\mathfrak h_m^b[\chi_{j} u]
          -\int\sum_{j}|\nabla\chi_{j}|^2|u|^2\dd x
\]
follows by expanding the gradients and using $\sum\chi_{j}\nabla\chi_{j}=0$ (the IMS localization formula \cite[Theorem~3.2]{CFKS}).
Choose $R$ so large that $C/R^2\le \delta_{\rm rad}/2$, and then take $Z,b$ as
above. For $u$ supported outside the cylinder
$\{r\le2R,\ |z|\le Z\}$, the inner radial cutoff meets only the axial
region of \eqref{eq:axial-barrier}, while the outer cutoff lies in the
radial region already controlled. Hence in both occupied sectors
\begin{equation}\label{eq:outer-gap}
 \mathfrak h_m^b[u]\ge \delta_{\rm out}\|u\|_{2}^2,\qquad \delta_{\rm out}=\delta_{\rm rad}/2>0,
\end{equation}
uniformly for small $b$ and all $k\in[k_-,k_+]$.

\smallskip\noindent\emph{The local limit and its gap.}
By \eqref{eq:compact-limit}, on every fixed ball the sector forms
converge to those of the separable operator
\[
 H_m^0=h_m^{\rm pl}+
    \bigl(-\partial_z^2+\omega_1^2 z^2-\omega_1\bigr).
\]
Here $h_m^{\rm pl}=-\partial_r^2-r^{-1}\partial_r+v_t+(m/r+a_t)^2$
is the operator $h_m$ of Section~\ref{app:ordering}, acting on functions of $r$.
More explicitly, $v_*\to v_t+\omega_1^2z^2-\omega_1$ locally
uniformly by the formula for $\Delta f_{t,b}/f_{t,b}$ and positivity
of its limit on the ball. Also $a_*/r\to a_t/r$ and $a_*^2\to a_t^2$
locally uniformly by the formulas in $s$. For each fixed $m$, the
centrifugal term $m^2/r^2$ cancels when we subtract the potential in
$H_m^0$ from that in $h_m^b$. The difference therefore tends uniformly
to zero even on balls meeting the axis.
All these assertions are uniform in $k\in[k_-,k_+]$. Write $\mathfrak h_m^0$
for the limiting form, $e_m^0$ for its ground-state energy, and $\psi_m^0$
for the normalized positive orbital amplitude at that energy.
Up to normalization in $2\pi r\dd r\dd z$, $\psi_m^0$ is the product
of the planar orbital amplitude ($f_t$ for $m=0$ and $q_tf_t$ for $m=-1$)
and $e^{-\omega_1 z^2/2}$. Its energy is $e_0^0=0$ or
$e_{-1}^0=e_{g,t}$. The ground-state energy of the shifted one-dimensional
harmonic oscillator is $0$, a simple eigenvalue, and its first excited
level is $2\omega_1$. Decomposing
each tensor factor into its ground-state eigenspace and its orthogonal complement
shows that on $(\psi_m^0)^\perp$ the energy is at least
$e_m^0+\min\{\delta_{\rm pl},2\omega_1\}$. By our choice of $\gamma$, this is
bounded below by a number $\delta_{\rm in}>0$ uniform in $k$ and $m=0,-1$.
Consequently, for every $u$ in the form domain of $\mathfrak h_m^0$,
\begin{equation}\label{eq:inner-gap}
 \mathfrak h_m^0[u]\ge \delta_{\rm in}\|u\|_{2}^2
       -(\delta_{\rm in}-e_m^0)|\langle \psi_m^0,u\rangle|^2 .
\end{equation}
For $b>0$, let $\psi_m^b$ denote the corresponding normalized orbital
amplitude, obtained from $f_{t,b}$ for $m=0$ and $qf_{t,b}$ for $m=-1$.
From \eqref{eq:compact-limit} and \eqref{eq:F-decay},
$\|\psi_m^b-\psi_m^0\|_{2}\to0$ uniformly in $k$. In particular the normalization
factors stay bounded away from zero, by positivity and compactness of
the parameter interval. The limiting orbital amplitudes $\psi_m^0$ also have
uniformly small $L^2$ tails.

\smallskip\noindent\emph{A bound on the entire orthogonal complement.}
Let $\delta_*=\min\{\delta_{\rm in},\delta_{\rm out}\}$, where $\delta_{\rm in}$ is the lower
bound on $(\psi_m^0)^\perp$ in \eqref{eq:inner-gap} and $\delta_{\rm out}$ is the
lower bound outside the cylinder in \eqref{eq:outer-gap}. Choose a second quadratic
partition $\chi^2+\tilde\chi^2=1$ with cutoffs radial in $|x|$, with $\chi=1$ on the ball
$|x|\le L$, $\chi=0$ on $|x|\ge2L$, and localization error at most
$C/L^2$. Take $L$ so large that the ball $|x|\le L$ contains the preceding cylinder.
For a normalized $u\perp \psi_m^b$, applying \eqref{eq:inner-gap} to
$\chi u$ gives an overlap term that we estimate by
\[
 |\langle \psi_m^0,\chi u\rangle|
 =|\langle\chi \psi_m^0-\psi_m^b,u\rangle|
 \le\|(1-\chi)\psi_m^0\|_{2}+\|\psi_m^0-\psi_m^b\|_{2} .
\]
The first term can be made uniformly small by increasing $L$.
For this fixed $L$ the second is uniformly small when $b$ is small.
For each $m\in\{0,-1\}$, compare the potential in $h_m^b$ with that
in its limit $H_m^0$. Let $\epsilon_{b,L}$ be the supremum of the
absolute value of their difference over $|x|\le2L$, $k\in[k_-,k_+]$, and
$m\in\{0,-1\}$, with the common centrifugal term $m^2/r^2$ canceled.
For fixed $L$, the local convergence above gives $\epsilon_{b,L}\to0$
as $b\downarrow0$.
Applying \eqref{eq:inner-gap} to $\chi u$, \eqref{eq:outer-gap} to
$\tilde\chi u$, and using $\|\chi u\|_{2}^2+\|\tilde\chi u\|_{2}^2=1$ yields
\[
 \mathfrak h_m^b[u]\ge \delta_* - C/L^2-\epsilon_{b,L}
       -C\bigl(\|(1-\chi)\psi_m^0\|_{2}+\|\psi_m^0-\psi_m^b\|_{2}\bigr)^2 .
\]
Thus, first taking $L$ large and then $b$ small, the form on
$(\psi_m^b)^\perp$ is bounded below by $\delta_*/2>0$. This variational
estimate controls discrete and essential spectrum alike, by the min--max principle
\cite[Theorems~XIII.1 and~XIII.2]{RS4}. If the spectral subspace of $h_m^b$ for $(-\infty,\delta_*/2)$ had dimension at
least two, it would contain a normalized $u\perp \psi_m^b$, and the spectral
theorem would give $\mathfrak h_m^b[u]<\delta_*/2$. Hence the spectrum of
$h_m^b$ below $\delta_*/2$ consists of the eigenvalue $0$ (for $m=0$) or $e_b$
(for $m=-1$) alone, with multiplicity one. In particular
the two explicit eigenvalues are simple in their sectors.

\smallskip\noindent\emph{The remaining sectors and the choice of parameters.}
For $m\notin\{0,-1\}$, the excess over the sector-zero form on the
same orbital amplitude is $(m^2+2mU_b)/r^2\ge c/r^2$ as a multiplication
operator, since $0\le U_b\le U_1<1$ uniformly. On the fixed region
$A=\{1/2<r<2,\ |z|<1\}$ the normalized $\psi_0^b$ has
$\|\mathbf1_A \psi_0^b\|_{2}\ge c_A'>0$, by its convergence to the positive
limit and compactness of $[k_-,k_+]$. If a normalized orbital amplitude has a component
of norm at least $c_A'/4$ perpendicular to $\psi_0^b$, its sector-zero
energy is at least $(\delta_*/2)(c_A'/4)^2$. Otherwise it has norm at
least $c_A'/2$ on $A$ by the triangle inequality as in
Section~\ref{app:ordering}, and its excess angular energy is at least
$(c/4)(c_A'/2)^2$. Both bounds are uniform in $m$.
Take $\Sigma_*>0$ to be the minimum of these two numbers and $\delta_*/2$.
The angular Fourier decomposition gives the asserted gap for the full
operator. Indeed, by Section~\ref{sec:sectors} the angular
sectors reduce $h_*$, and the part of $h_*$ in the sector $m$ is $h_m^b$,
with form $\mathfrak h_m^b$. Hence the spectrum of $h_*$ is the closure of
the union of the sector spectra, and multiplicities add. For all
sufficiently small $b$, $e_b<0$ because the
planar energies are uniformly negative for the fixed $\gamma$.
Since $e_b<0<\Sigma_*\le\delta_*/2$, the eigenvalues $e_b$ and $0$
of $h_*$ are simple and the rest of the spectrum lies in
$[\Sigma_*,\infty)$.

Finally choose such a $b$, also so small that the
conclusions of Section~\ref{app:axial} hold, and then choose the value of
$k$ giving equal norms in Section~\ref{app:axial}. The
parameters are thus chosen in the order $[k_-,k_+]$, $\gamma$, $R$, $Z$, $L$,
$b$, $k$, and no constant depends on a parameter chosen after it. Set
$f=f_{t,b}/\|f_{t,b}\|_2$, $g=qf$, and $e_g=e_b$. Both orbitals are
normalized. The spectral statements above hold for every
$k\in[k_-,k_+]$, hence for this $k$. This gives Lemma~\ref{lem:seed}\ref{part:seed-spectrum}
and the eigenfunctions in Lemma~\ref{lem:seed}\ref{part:seed-orbitals}. By
Section~\ref{app:axial}, $v_*\in L^\infty_{\mathrm{ax}}\cap C^\infty(\R^3)$
and $a_*\et$ is smooth and bounded. The positivity of $f$ and $g/r$ at the axis follows from
the smooth positive factors above. The definition of $a_*$ gives
\eqref{eq:reference-amplitude} by continuous extension at $r=0$.
The decay of $q/p$ and \eqref{eq:F-decay} give
\eqref{eq:reference-decay}, and normalization preserves the strict
sign of \eqref{eq:reference-mass}. Finally
$q=\sqrt t\,Q_\gamma(r)\sech(bz)$ gives $q(1,0)=\sqrt t$ and
\eqref{eq:reference-ratio} for $r>0$. The stated energy follows from
\eqref{eq:planar-energy} and the axial shift $b^2$. This proves
Lemma~\ref{lem:seed}. \qed

\section*{Declarations}

\subsection*{Funding}
The author acknowledges support from the European Research Council
through the ERC Starting Grant REGAL (grant agreement No.~101041487).
The Research Council of Norway provided support through its Centres of
Excellence scheme (Hylleraas Centre for Quantum Molecular Sciences,
project No.~262695) and through QSTAR, Centre for Quantum Computing and
Applications (project No.~361617).

\subsection*{Competing interests}
The author has no competing interests to declare that are relevant to
the content of this article.

\subsection*{Data availability}
Data sharing is not applicable to this article, as no datasets were
generated or analyzed.

\subsection*{Use of generative AI}
OpenAI Codex (Astra 6.2) and Anthropic's Claude (Fable 5.2 and Opus 5.5)
were used during the preparation of this manuscript to assist with
language and \LaTeX{} editing, preparation of schematic figures,
mathematical exposition and derivations, and checks of calculations and
references. The proofs in this manuscript were developed using these
tools. The author takes full responsibility for the content of the
manuscript.

\end{document}